\documentclass[aps,pra,reprint,superscriptaddress,amsmath,amssymb,floatfix]{revtex4-2}

\usepackage[utf8]{inputenc}
\usepackage[T1]{fontenc}
\usepackage{graphicx}
\usepackage{bm}
\usepackage{xcolor}
\usepackage[colorlinks=true,linkcolor=blue,citecolor=blue,urlcolor=blue]{hyperref}

\newcommand{\xiloc}{\xi_{\mathrm{loc}}}
\newcounter{qlisti}
\newenvironment{qlist}{\begin{list}{(\arabic{qlisti})}{\usecounter{qlisti}\setlength{\topsep}{3pt}\setlength{\partopsep}{0pt}\setlength{\itemsep}{2pt}\setlength{\parsep}{0pt}\setlength{\leftmargin}{2.1em}\setlength{\labelwidth}{1.7em}\setlength{\labelsep}{0.4em}}}{\end{list}}
\newcommand{\sech}{\operatorname{sech}}
\newcommand{\arccosh}{\operatorname{arccosh}}

\begin{document}

\title{Localization of probe pulses in spatiotemporal Bragg gratings induced by noisy soliton trains in optical fibers: Theory and simulations}

\author{A. F. Morais}
\email{apiano.morais@urca.br}
\affiliation{Laborat\'orio de F\'isica Computacional Aplicada, Universidade Regional do Cariri, 63041-235, Juazeiro do Norte, Cear\'{a}, Brazil}

\author{C. E. S. Nogueira}
\affiliation{Laborat\'orio de F\'isica Computacional Aplicada, Universidade Regional do Cariri, 63041-235, Juazeiro do Norte, Cear\'{a}, Brazil}

\date{\today}

\begin{abstract}
A periodic train of fundamental solitons in an optical fiber imprints, through cross-phase modulation, a moving index grating that acts on a group-velocity-matched probe as a spatiotemporal Bragg grating. We study how the noise of a real pump train, namely timing jitter and pulse-to-pulse energy fluctuations, turns this grating into a one-dimensional disordered medium in which probe pulses undergo Anderson localization in time. Mapping the probe equation onto a Schr\"odinger problem with a lattice of $\sech^2$ barriers, we compute Bloch bands, Lyapunov exponents and transmission statistics with transfer matrices, and test them with split-step simulations. At weak disorder the localization length scales as the inverse square of the noise amplitude and varies by orders of magnitude between bands; a closed-form second-order theory traces this, for jitter, to the reflectance of a single soliton barrier. At strong jitter it saturates at the random-phase limit of a single barrier, the regime of the disorder considered in the original proposal. The fluctuations of the transmission obey single-parameter scaling in the allowed bands but not in the gaps, and, for equal relative amplitudes, timing jitter localizes the probe far more strongly than energy noise. In the time domain, the profiles of probe wave packets reproduce the transfer-matrix localization length. When fiber loss, third-order dispersion and Raman scattering act on the pump, the solitons widen, the Raman self-frequency shift converts energy noise into a growing timing jitter, and the mean Raman delay of the train accelerates the grating with respect to the probe. For 0.5-ps solitons this hides the localization within a kilometer, whereas with 1-ps solitons and a controlled jitter of 500~fs it remains observable over 2 to 3~km of fiber. A quasiperiodic, Aubry--Andr\'e modulation of the pulse timing localizes the probe only above a threshold, of a few tens of femtoseconds for a 10-ps spacing in the lower bands, where all the states of a band localize together; near and above the barrier top, localized and extended states coexist, separated by mobility edges. These results set the timing and energy stability that a pump source needs in order to observe, or to avoid, temporal Anderson localization in fibers.
\end{abstract}

\maketitle
\section{Introduction}
\label{sec:intro}

Anderson showed that a particle placed on one site of a lattice with random site energies does not diffuse away when the spread of these energies is large enough compared with the hopping between sites: its wave function stays localized near the initial site~\cite{anderson1958}. In one dimension, an arbitrarily weak uncorrelated disorder suffices to localize every eigenstate of a wave equation~\cite{abrahams1979,kramer1993}. Wave transport is then suppressed exponentially over the localization length $\xiloc$, which depends on the energy (or frequency) and on the strength of the disorder~\cite{kramer1993} and on its correlations~\cite{izrailev2012}. Optics has offered some of the cleanest tests of this physics, from disordered photonic lattices~\cite{schwartz2007,lahini2008,segev2013} to localization--delocalization transitions without disorder in quasiperiodic waveguide arrays~\cite{lahini2009}, including energy-dependent transitions at mobility edges~\cite{chang2025}, and in photonic moir\'e lattices~\cite{wang2020}, while matter waves have provided the corresponding atomic examples~\cite{roati2008}. In synthetic lattices of time slots formed by coupled fiber loops, Anderson localization has been analyzed for random coupling~\cite{pankov2019} and observed even for wave packets whose wave numbers lie outside the spectrum of a correlated disorder~\cite{dikopoltsev2022}. In optical fibers, randomly spaced Bragg gratings localize light along the fiber axis~\cite{shapira2005}, and any amount of disorder makes the average transmittance of a long Bragg grating decay exponentially with its number of layers~\cite{mafi2015}; random fiber Bragg gratings also provide the feedback of random fiber lasers~\cite{gagne2009}.

A second line of work has moved the scattering structure from space into time. A moving refractive-index boundary, created for instance by an intense pump pulse, reflects and refracts optical pulses in time~\cite{plansinis2015}; the same mechanism underlies the fiber-optical event horizon~\cite{philbin2008,demircan2011}. Periodic modulations in both space and time form spatiotemporal photonic crystals~\cite{biancalana2007}, and purely temporal modulations form photonic time crystals, whose momentum gaps support amplification and $k$-gap solitons~\cite{pan2023}. Temporal disorder in such media amplifies the field~\cite{sharabi2021}, whereas weak temporal disorder in a photonic time crystal has been predicted to localize it in time: the field grows and then decays exponentially over a localization time, uniformly in space~\cite{eswaran2025}. In a photonic time quasicrystal, the corresponding Aubry--Andr\'e transition has been predicted to occur at a mobility edge in wave number, above which light stops propagating and grows~\cite{chen2026}. When the modulation is periodic in both space and time, Kerr nonlinearity has been predicted to support ``event solitons'', localized in both space and time, inside mixed frequency and wave-number gaps~\cite{zhang2026}.

Zhang, Donaldson, and Agrawal recently showed that a periodic train of pump pulses propagating as fundamental solitons in a silica fiber creates, through cross-phase modulation (XPM), a spatiotemporal Bragg grating for a probe whose group velocity matches that of the pump~\cite{zhang2024}. They computed the band structure of this grating, showed that probe pulses with frequencies inside a gap are reflected, and showed that displacing the pump pulses at random produces a localized probe eigenstate, a photonic analog of Anderson localization~\cite{zhang2024}. The modes of a linear probe trapped by a periodic pulse train through XPM had been obtained exactly earlier, from a Lam\'e equation~\cite{dikande2010}. Bragg-type reflection from a chain of equally spaced solitons had also been found numerically for weak dispersive waves of the same field, together with the temporal analog of a Fabry--Perot resonator formed by two solitons~\cite{voytova2016}. Earlier still, a traveling-wave grating photoinduced through XPM by the beat of two pump waves had opened a gap in wave number for a copropagating signal, inside which resonance solitons were trapped~\cite{vansimaeys2004}. The results of Ref.~\cite{zhang2024}, together with temporal reflection and the temporal waveguides and resonators formed by solitons, are reviewed in Ref.~\cite{agrawal2025}, which also notes that, unlike a photonic time crystal, such a grating is expected to conserve the number of photons and therefore cannot amplify the probe parametrically. Trapping of light by the dynamical evolution of a high-order soliton pump has since been observed in a 5-km fiber~\cite{torres2026}. A periodic potential in retarded time can also be imposed electro-optically: with a phase modulator in a recirculating fiber loop, gap solitons and truncated nonlinear Bloch waves have been observed in such a temporal lattice~\cite{bersch2012}. Quasiperiodic versions of such copropagating structures have also been considered: a quasiperiodic support wave, which third-order dispersion makes possible in a channel with normal dispersion, localizes a weak copropagating signal in time, in analogy with Aubry--Andr\'e localization~\cite{yazdani2025}, and a quasiperiodic modulation of the soliton amplitudes supports non-dispersive probe pulses~\cite{konotop2025}.

The disordered case of Ref.~\cite{zhang2024} was a demonstration: one disorder strength, one eigenstate and one propagation example, with no localization length and no statistics. Real pump trains are noisy in two distinct ways. Timing jitter displaces the barriers that the solitons imprint on the probe, whereas pulse-to-pulse energy noise changes their height and width together, because a fundamental soliton keeps its peak power times its squared width fixed. The aim of this work is to establish whether, how strongly and under which conditions the noise of a real pump train localizes a probe in time, and what an experiment needs in order to observe it. We address four questions:
\begin{qlist}
\item How does $\xiloc$ depend on the type and the amplitude of the noise and on the probe frequency, that is, on the band of the grating in which the probe propagates?
\item Do the fluctuations of the transmission obey the single-parameter scaling (SPS) of one-dimensional localization~\cite{kramer1993,anderson1980,deych2000}?
\item Does the localization survive in a real fiber, where loss and Raman scattering change the pump along the fiber and the probe has its own Kerr nonlinearity, and what fiber length, noise level and measurement would an experiment need?
\item Can a deterministic, quasiperiodic modulation of the pulse timing replace the noise, and how does the localization it produces differ from that of random jitter?
\end{qlist}

We map the probe equation onto a Schr\"odinger problem with a lattice of $\sech^2$ barriers (Sec.~\ref{sec:model}) and answer these questions with transfer matrices and split-step simulations of probe wave packets (Sec.~\ref{sec:methods}). In brief (Secs.~\ref{sec:results} and \ref{sec:discussion}): (1)~At weak disorder $\xiloc$ scales as the inverse square of the jitter or energy-noise amplitude, with prefactors that change by orders of magnitude between bands; for jitter, a closed-form weak-disorder theory, $\gamma=2k^2\langle x_m^2\rangle R_b/T_b$, traces them to the reflectance of a single barrier. For strong jitter the Lyapunov exponent saturates at the random-phase limit set by a single soliton barrier, the regime of the disorder used in Ref.~\cite{zhang2024}. For equal relative amplitudes, timing jitter localizes the probe far more strongly than energy noise. The eigenstate profiles of narrow probe packets give the transfer-matrix localization length, within 22\% in all eight cases tested. (2)~In the allowed bands the fluctuations of $\ln T$ follow SPS once $\xiloc$ exceeds the crossover length of Ref.~\cite{deych2000} about tenfold; in the gaps they do not. A simulated measurement with a short broadband probe recovers $T(\kappa)$ only up to a resolution set by the propagation distance, which also narrows the measured distribution of $\ln T$. (3)~Loss and the Raman self-frequency shift change the grating fast enough that it stays frozen only over the first one or two kilometers, whereas the Kerr nonlinearity of the probe changes the localized cloud by less than 2\% up to a peak power of 1.2~W. An experiment therefore needs a localization length of a few pulses, which a controlled jitter of a few hundred femtoseconds provides, and wider pump solitons: for 0.5-ps solitons the mean Raman delay of the train masks the localization, whereas with 1-ps solitons a jittered train holds the probe about 30\% closer to its launch position than a periodic train over 2 to 3~km; in a standard single-mode fiber, where the grating is stronger ($C_x\approx5$), the same 100-fs jitter localizes the probe within 5 to 13 pulses, explored in 1 to 2~km. A shot-to-shot test of SPS also needs a probe spectrum narrower than the spacing of the transmission resonances, and thus a much longer frozen grating. (4)~A quasiperiodic, Aubry--Andr\'e modulation of the timing localizes the probe only above a threshold: in the bands below the barrier top all the states of a band localize together, near the threshold of a tight-binding mapping onto the Aubry--Andr\'e model~\cite{aubry1980}, whereas near and above the barrier top localized and extended states coexist, separated by mobility edges. Section~\ref{sec:discussion} converts the results to physical units, for an idealized and a standard single-mode fiber, and discusses experimental requirements and limitations.

\section{Model}
\label{sec:model}

\subsection{Pump soliton train and probe equation}

The pump field $B(z,T)$ propagates in the anomalous-dispersion regime ($\beta_{2s}<0$) as a train of fundamental solitons,
\begin{equation}
|B(z,T)|^2 = P_s \sum_m \sech^2\!\left(\frac{T - mT_d}{T_1}\right),
\label{eq:train}
\end{equation}
with $P_s T_1^2 = |\beta_{2s}|/\gamma_s$ and pulse spacing $T_d \gg T_1$, so that soliton interactions can be neglected: two in-phase fundamental solitons separated by $T_d$ attract each other and first collide after a distance $(\pi/4)(T_1^2/|\beta_{2s}|)\exp(T_d/2T_1)$ [Eq.~(5.4.28) of Ref.~\cite{agrawalNFO}], about 220~km for the parameters of Table~\ref{tab:units}. In the frame moving with the pump, the probe $A(z,T)$ at a group-velocity-matched frequency in the normal-dispersion regime ($\beta_2>0$) obeys
\begin{equation}
i\frac{\partial A}{\partial z} - \frac{\beta_2}{2}\frac{\partial^2 A}{\partial T^2} + 2\gamma_c |B|^2 A + \gamma_p |A|^2 A = 0 ,
\label{eq:probe}
\end{equation}
where $\gamma_c$ is the cross-phase coefficient. Equation~\eqref{eq:probe} is the model of Ref.~\cite{zhang2024}, to which we add the probe's own Kerr term with coefficient $\gamma_p$. With $\tau = T/T_d$, $\xi = z\beta_2/T_d^2$ and $u = A/\sqrt{P_0}$, Eq.~\eqref{eq:probe} becomes
\begin{gather}
i\frac{\partial u}{\partial \xi} - \frac12 \frac{\partial^2 u}{\partial \tau^2} + V(\tau)\,u + g|u|^2u = 0, \label{eq:norm}\\
V(\tau) = \frac{C_x}{\tau_1^2}\sum_m \sech^2\!\left(\frac{\tau-m}{\tau_1}\right), \label{eq:V}
\end{gather}
with $\tau_1 = T_1/T_d$, $C_x = 2(\gamma_c/\gamma_s)(|\beta_{2s}|/\beta_2)$ and $g = \gamma_p P_0 T_d^2/\beta_2$. We use $C_x = 2$ as in Ref.~\cite{zhang2024}, and $\tau_1 = 0.1$ and $0.05$. Each soliton imprints a barrier of height $V_0 = C_x/\tau_1^2$. In the frame of the pump the grating is stationary, so the probe energy $\int|u|^2 d\tau$ is conserved. Unlike in photonic time crystals, there is therefore no parametric amplification. For quadratic dispersion, a residual group-velocity mismatch adds a term $\propto \partial u/\partial\tau$ that a Galilean transformation removes; it only shifts the probe frequency. With third-order dispersion the same shift still removes it, with $\beta_2$ taken at the shifted frequency, and Eq.~\eqref{eq:norm} gains a term $-ib_3\,\partial^3u/\partial\tau^3$, where $b_3=\beta_3/(6\beta_2T_d)=8\times10^{-5}$ for $\beta_3=0.1$~ps$^3$/km and the parameters of Table~\ref{tab:units}. Because this term is odd in frequency, to first order in $b_3$ it shifts both components $e^{\pm i\Omega\tau}$ of a stationary state [Eq.~\eqref{eq:schr}] by the same wavenumber, $b_3\Omega^2$, and changes only the Bloch phase. With the exact cubic dispersion in the transfer matrices (Sec.~\ref{sec:checks}), the band edges move by less than $10^{-4}V_0$ and $\xiloc$ changes by at most 0.3\% at the three values of $\kappa$ of Fig.~\ref{fig:scaling}, for both kinds of disorder; both changes grow as $b_3^2$. Unless stated otherwise we set $g=0$.

\subsection{Schr\"odinger mapping and a single soliton barrier}

Stationary solutions $u = a(\tau)e^{i\kappa\xi}$ of the linear problem satisfy
\begin{equation}
-\frac12 a'' + V(\tau)\,a = \kappa\, a ,
\label{eq:schr}
\end{equation}
a Schr\"odinger equation in which the propagation constant $\kappa$ plays the role of energy. Away from the barriers $a \propto e^{\pm i\Omega\tau}$ with $\kappa = \Omega^2/2$, where $\Omega$ is the normalized probe detuning. A single barrier $V_0\sech^2(\tau/\tau_1)$ is a P\"oschl--Teller barrier with dimensionless strength $U = 2V_0\tau_1^2 = 2C_x$, independent of $\tau_1$. Its transmission is known exactly (for $U>1/4$):
\begin{equation}
T_b(\kappa) = \frac{\sinh^2(\pi k\tau_1)}{\sinh^2(\pi k\tau_1)+\cosh^2\!\left(\pi\sqrt{U-1/4}\right)},
\label{eq:Tb}
\end{equation}
where $k=\sqrt{2\kappa}$. For $C_x=2$ ($U=4$), $T_b$ rises smoothly from 0 to 1; at the barrier top ($\kappa=V_0$, $k\tau_1=\sqrt{U}=2$) one has $T_b = 0.60$. Single-barrier reflection is therefore strong throughout the range of $\kappa$ studied here.

\subsection{Disorder models}
\label{sec:disorder}

\emph{Timing jitter.} The pulse centres are $m + x_m$, with $x_m$ independent and uniform in $[-w,w]$ (rms $w/\sqrt3$); then $V(\tau) = (C_x/\tau_1^2)\sum_m \sech^2[(\tau-m-x_m)/\tau_1]$.

\emph{Soliton-energy noise.} Pulse $m$ carries the energy $E(1+\varepsilon_m)$, with $\varepsilon_m$ uniform in $[-e,e]$ (here over 81 equally spaced values). If each pulse is a fundamental soliton, $P_m T_m^2$ is fixed, so the peak grows as $(1+\varepsilon_m)^2$ and the width shrinks as $1/(1+\varepsilon_m)$:
\begin{equation}
V(\tau) = \frac{C_x}{\tau_1^2}\sum_m (1+\varepsilon_m)^2\sech^2\!\left[\frac{(1+\varepsilon_m)(\tau-m)}{\tau_1}\right].
\label{eq:Venergy}
\end{equation}
Energy noise thus changes the barrier area, $\propto 1+\varepsilon_m$, and its shape together. A sech pulse launched with the nominal width but the energy $E(1+\varepsilon_m)$ is not a soliton: it reshapes and sheds dispersive radiation, which we neglect. In split-step solutions of Eq.~\eqref{eq:gnlse} with $\alpha=\beta_3=T_R=0$ (Sec.~\ref{sec:checks}), a pulse with $|\varepsilon_m|\le0.1$ settles within 30 soliton periods ($\xi\approx0.1$), up to a breathing below 1\%, into a soliton whose mean amplitude is $2\sqrt{1+\varepsilon_m}-1=1+\varepsilon_m+O(\varepsilon_m^2)$ times the nominal one, within $2\times10^{-4}$, as inverse scattering predicts~\cite{satsuma1974}. The radiation carries the rest of the energy, a fraction $(\sqrt{1+\varepsilon_m}-1)^2/(1+\varepsilon_m)\approx\varepsilon_m^2/4$~\cite{satsuma1974}, below 0.3\%. To first order in $\varepsilon_m$, which is all that Eq.~\eqref{eq:ge} uses, the reshaped barriers are thus those of Eq.~\eqref{eq:Venergy}; at second order $\varepsilon_m$ becomes $2(\sqrt{1+\varepsilon_m}-1)$, whose variance at $e=0.1$ is 0.2\% larger.

\emph{Quasiperiodic timing.} A deterministic alternative to jitter is the Aubry--Andr\'e modulation $x_m=\lambda\cos(2\pi\nu m+\phi)$, with the inverse golden mean $\nu=(\sqrt5-1)/2$ and a phase $\phi$, the timing counterpart of the incommensurate potential of Aubry and Andr\'e~\cite{aubry1980} (Sec.~\ref{sec:qp}).

\section{Methods}
\label{sec:methods}

\subsection{Transfer matrices and Bloch bands}

For each barrier we integrate Eq.~\eqref{eq:schr} over the window $|\tau-\tau_m|<L_w=0.4$ with a fourth-order Runge--Kutta scheme (step $5\times10^{-4}$). This gives the real, unimodular matrix $\mathsf{B}_m(\kappa)$ acting on $(a,a')$. Outside the window, $V<10^{-5}V_0$ for all disorder strengths used here, and it is neglected. Between barriers, the free propagation over the distance $d_m = 1-2L_w+x_{m+1}-x_m$ is exact,
\begin{equation}
\mathsf F(d) = \begin{pmatrix} \cos kd & k^{-1}\sin kd\\ -k\sin kd & \cos kd\end{pmatrix},
\end{equation}
and a train of $N$ pulses has $\mathsf M_N = \mathsf B_N \mathsf F(d_{N-1})\mathsf B_{N-1}\cdots \mathsf F(d_1)\mathsf B_1$. For the periodic train, the half-trace $D(\kappa)=\tfrac12\mathrm{Tr}\,\mathsf M_{\rm cell}$ gives the Bloch phase $q=\arccos D$ in the allowed bands ($|D|\le1$) and the attenuation per period $\gamma_0 = \arccosh|D|$ in the gaps. For the band structure we also integrated full periods that include the tails of the ten nearest pulses (step $10^{-3}$, $1.5\times10^5$ values of $\kappa$). For the quasiperiodic trains of Sec.~\ref{sec:qp} we use $L_w=0.3$, so that the windows do not overlap up to $\lambda=0.2$; outside it $V<3\times10^{-5}V_0$, and changing $L_w$ from 0.4 to 0.3 changes $D$ by less than $4\times10^{-4}$. For the integrated density of states (Secs.~\ref{sec:sps} and \ref{sec:qp}) we follow the Pr\"ufer angle $\theta$ of the solution, defined by $a=r\sin\theta$ and $a'/k=r\cos\theta$: it grows by $kd_m$ in each free segment and is integrated with the same Runge--Kutta steps through each window, and $\theta/\pi$ counts the zeros of the solution, whose number per pulse is $\mathcal{N}$.

\subsection{Lyapunov exponent and transmission statistics}

For a train embedded in free space,
\begin{equation}
T = \frac{4}{M_{11}^2+M_{22}^2+k^2M_{12}^2+k^{-2}M_{21}^2+2},
\label{eq:T}
\end{equation}
and products are renormalized every eight barriers. The Lyapunov exponent and the localization length are
\begin{equation}
\gamma = -\lim_{N\to\infty}\frac{\langle \ln T\rangle}{2N}, \qquad \xiloc = \gamma^{-1},
\label{eq:gamma}
\end{equation}
in units of the pulse spacing; $\langle\cdot\rangle$ is the ensemble average. For spectra (Fig.~\ref{fig:spectra}) we use $N=2000$ and 32 realizations and discard points with $\langle-\ln T\rangle<4$. For the scaling with disorder strength (Fig.~\ref{fig:scaling}) we use $N=10^5$, 48 realizations, and estimate $\gamma$ from the slope of $\langle-\ln T\rangle$ between $N=2.5\times10^4$ and $10^5$, which removes boundary terms of order $1/N$. Single-parameter scaling predicts $\mathrm{var}(\ln T) = -2\langle\ln T\rangle$ for $N\gg\xiloc$~\cite{anderson1980}. We test it with 512 realizations and $N=64$ to 4096. When the phases $k d_m$ are uniformly random, $\langle\ln T\rangle$ is additive over barriers and
\begin{equation}
\gamma \to \gamma_{\rm rp} = -\tfrac12\ln T_b(\kappa),
\label{eq:grp}
\end{equation}
which we call the random-phase limit.

\subsection{Split-step simulations}
\label{sec:splitstep}

In the time domain we integrate Eq.~\eqref{eq:norm} with a symmetric split-step Fourier method, in which the dispersion step is exact and the potential (and Kerr) step is applied in the time domain, with absorbing layers at the window edges. For the wave packets of Fig.~\ref{fig:timedomain} we use 40\,960 points over 128 pulse spacings and $\Delta\xi=10^{-4}$; for the other normalized runs, 160 points per pulse spacing and $\Delta\xi=2\times10^{-4}$. The initial probe is the Bloch wave of the periodic train at $\kappa = 1.087V_0$ (the propagation constant of the localized state of Ref.~\cite{zhang2024}) under a Gaussian envelope of width $\sigma_0$ pulse spacings, $\exp[-\tau^2/(2\sigma_0^2)]$.

\emph{Eigenstate profiles.} A packet of finite width excites eigenstates over a range of $\kappa$, and those away from the central $\kappa$ have longer tails. To keep only the eigenstates at $\kappa$, we accumulate during the propagation the windowed Fourier transform
\begin{equation}
U_\kappa(\tau) = \int_0^{\xi_{\max}} u(\tau,\xi)\,e^{-i\kappa\xi}\,h(\xi/\xi_{\max})\,d\xi ,
\label{eq:proj}
\end{equation}
where $h$ is a Hann window; its resolution in $\kappa$ is about $4\pi/\xi_{\max}$. The energy of $U_\kappa$ in each pulse interval, $P_m(\kappa)$, averaged as $\langle\ln P_m\rangle$ over realizations, decays as $-2|m|/\xiloc$. We fit this decay with a straight line from $|m|=4\sigma_0$, where the launch envelope has fallen to $e^{-16}$, outward over the range in which the profiles obtained with windows $\xi_{\max}/2$ and $\xi_{\max}$ keep a constant ratio within a factor of 3 (the light has arrived there and the states at $\kappa$ are resolved), and only where $\langle P_m\rangle>10^{-11}$, well above the numerical floor near $10^{-13}$. We accept an estimate only if this range extends at least $1.5\,\xiloc$ beyond $|m|=4\sigma_0$. We use $\sigma_0=10$, $\xi_{\max}=10$ ($\xi_{\max}=28$ for the two cases with the longest $\xiloc$ at $\kappa=0.80V_0$), a window of $\pm200$ pulse spacings and 24 realizations per case. The error of $\xiloc$ is the standard error of the slopes fitted to each realization over the same intervals.

\emph{Simulated transmission measurement.} A Gaussian probe pulse whose spectrum covers $0.9\le\kappa/V_0\le1.25$ starts 15 pulse spacings before a frozen train of $N=50$ pulses. Two detectors record the field as a function of $\xi$, one 6 spacings after the last pulse and one 6 spacings before the launch point. With $F_D(\kappa)$ and $F_R(\kappa)$ the Fourier transforms of these records along $\xi$, and $F_{\rm free}$ that of the same pulse without the train, $T(\kappa)=|F_D|^2/|F_{\rm free}|^2$ and $R(\kappa)=|F_R|^2/|F_{\rm free}|^2$. The record length $\xi_{\max}$ is twice the free transit time of the slowest spectral component from the launch point to the detector, its last 20\% is tapered with a $\cos^2$ window, and the resolution is about $2\pi/\xi_{\max}$. For a direct comparison, we also pass the exact transmission through the same record: from the complex transmission $H(\kappa)$ of each train relative to free propagation, obtained from $\mathsf M_N$, the detector record is rebuilt as the inverse Fourier transform of $H$ times the incident spectrum, then sampled, tapered and transformed as the simulated one.

\emph{Evolving pump.} To go beyond the frozen grating, we integrate in physical units the pump equation
\begin{align}
\frac{\partial B}{\partial z} ={}& -\frac{\alpha}{2}B - \frac{i\beta_{2s}}{2}\frac{\partial^2 B}{\partial T^2} + \frac{\beta_3}{6}\frac{\partial^3 B}{\partial T^3} \nonumber\\
&+ i\gamma_s\Big(|B|^2 - T_R\frac{\partial |B|^2}{\partial T}\Big)B ,
\label{eq:gnlse}
\end{align}
which includes fiber loss, third-order dispersion and the Raman response in its usual slowly varying form; it is Eq.~(2.3.43) of Ref.~\cite{agrawalNFO} without the self-steepening term, whose relative size $(\omega_0T_1)^{-1}$ is $2\times10^{-3}$ for a pump at 1550~nm. We integrate it together with Eq.~\eqref{eq:probe}, completed with the same loss and $\beta_3$ terms and driven by the XPM of the evolving pump. The probe is weak (1~mW peak) and does not act back on the pump. We take $\beta_{2s}=-\beta_2=-20$~ps$^2$/km, $\beta_3=0.1$~ps$^3$/km, $\gamma_s=\gamma_c=\gamma_p=1.3$~W$^{-1}$km$^{-1}$, $\alpha=0.2$~dB/km, $T_R=3$~fs, $T_1=0.5$~ps and $T_d=10$~ps, so that $C_x=2$, $\tau_1=0.05$ and $P_s=61.5$~W. The train has 64 pulses with jitter half-width 100~fs and energy spread $\pm1\%$, each launched as a fundamental soliton; the grid has 400 points per $T_d$ and $\Delta z=0.4$~m. The probe starts as the Bloch packet at $\kappa=1.087V_0$ with $\sigma_0=3$. For each noise realization we run the pump with and without the Raman term, and the probe also in the pump frozen at its launch shape. Each soliton is tracked by its center of mass in a window of $\pm4T_1$ around the position predicted from the two previous snapshots, taken every 50~m.

\subsection{Numerical checks}
\label{sec:checks}

The free-space transfer matrices reproduce $\cos\sqrt{2\kappa}$ to $5\times10^{-8}$. $|\det\mathsf M-1|<2\times10^{-7}$. The single-barrier transmission agrees with Eq.~\eqref{eq:Tb} to a relative $5.5\times10^{-6}$. The windowed and full-period half-traces differ by less than $2.3\times10^{-4}$ wherever $|D|<5$ and give the same band/gap classification at every sampled $\kappa$. Halving $\Delta\xi$ changes the split-step occupations by less than $10^{-5}$. The modulus of the synthesized transmission, $|H|^2$, agrees with Eq.~\eqref{eq:T} to $10^{-6}$ in $\ln T$. For the evolving pump, halving $\Delta z$ changes the soliton delays at 2~km by at most 10~fs, the timing disorder by 0.1\% and the rms distance of the probe by less than $0.01T_d$. The pump energy at 5~km is 0.792 of its launch value, against 0.794 for loss alone, and in a lossless fiber the mean Raman delay at 5~km, 127.4~ps, agrees with the value $4T_R\beta_2^2z^2/(15T_1^4)=128.0$~ps that follows from the self-frequency shift of a fundamental soliton~\cite{gordon1986} [Eqs.~(5.5.5) and (5.5.18) of Ref.~\cite{agrawalNFO}].

For the third-order dispersion of Sec.~\ref{sec:model}, we integrate $-\frac12a''-ib_3a'''+Va=\kappa a$ across each barrier window with RK4 (step $2\times10^{-4}$; halving it changes the matrices by $2\times10^{-10}$) and keep the two waves with $\kappa=W^2/2-b_3W^3$ near $W=\pm\sqrt{2\kappa}$. The third root, $W\approx1/(2b_3)$, couples to them through the barrier spectrum at that frequency, of order $e^{-\pi W\tau_1/2}\approx e^{-470}$, and is dropped. Each comparison of $\xiloc$ uses the same 192 trains of $4\times10^4$ pulses with and without the cubic term. The pump reshaping of Sec.~\ref{sec:disorder} is computed in soliton units with 8192 points over 400 soliton widths and a step of 0.004, over 64 soliton periods. The fiber of Sec.~\ref{sec:smf} is a step-index model of a standard single-mode fiber: the Sellmeier index of fused silica~\cite{agrawalNFO}, a core index higher by 0.33 to 0.40\%, a core radius that puts the zero-dispersion wavelength between 1302 and 1322~nm, the LP$_{01}$ mode in the weak-guidance limit and $n_2=2.6\times10^{-20}$~m$^2$/W, with $\gamma_c$ computed from the overlap area of the pump and probe modes.

\section{Results}
\label{sec:results}

\subsection{Band structure}

\begin{figure}[t]
\includegraphics[width=\columnwidth]{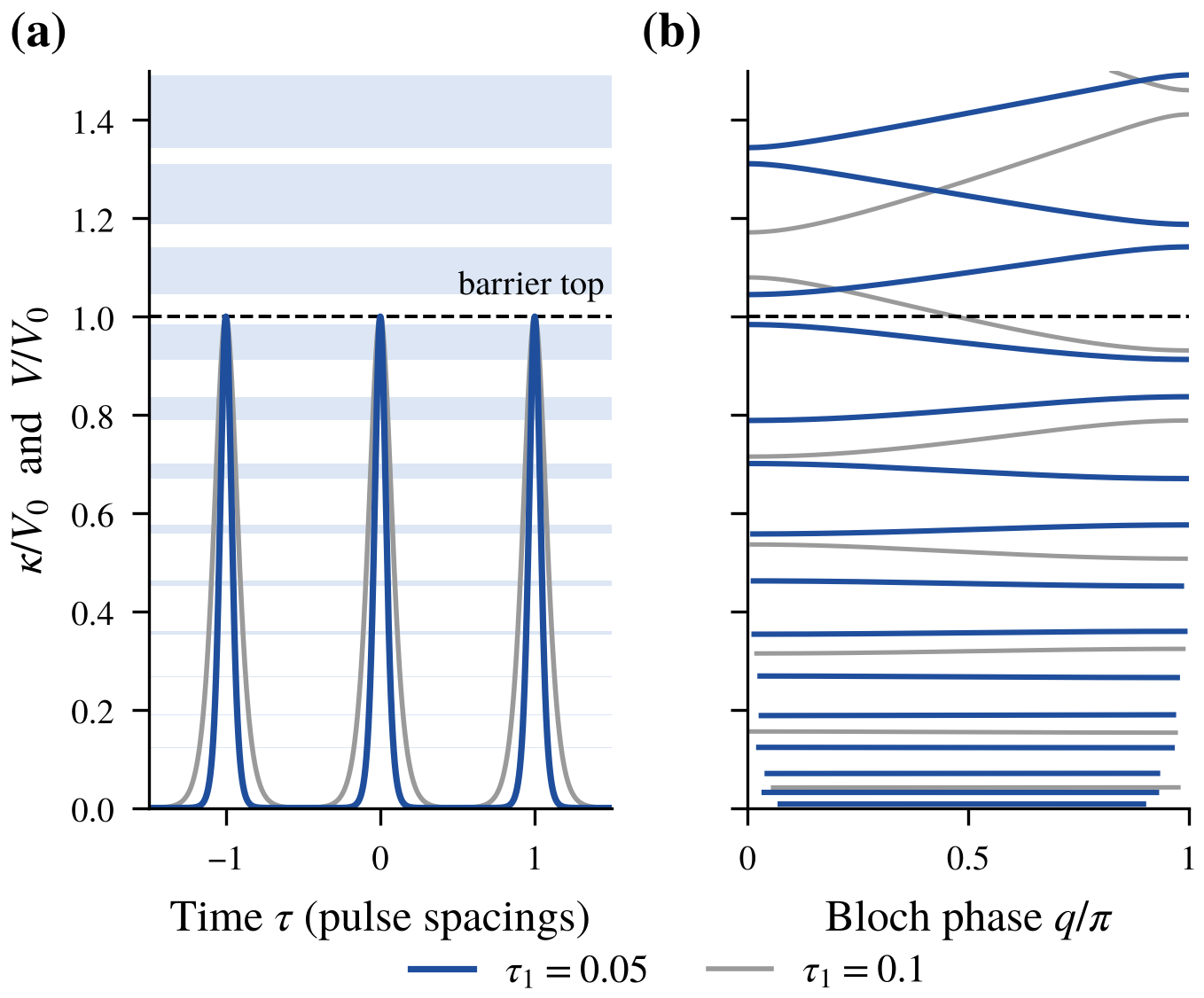}
\caption{(a) Pump-induced potential $V(\tau)$ for $\tau_1=0.05$ (blue) and $0.1$ (gray), in units of the barrier height $V_0=C_x/\tau_1^2$. Shaded strips: allowed bands for $\tau_1=0.05$. (b) Bloch bands, $\kappa/V_0$ versus Bloch phase $q$. Dashed line: barrier top. $C_x=2$.}
\label{fig:bands}
\end{figure}

Figure~\ref{fig:bands} shows the bands of the periodic train. Below the barrier top the bands are narrow tight-binding bands. Above it they widen and the gaps shrink as the single-barrier reflection decreases [Eq.~\eqref{eq:Tb}]. For $\tau_1=0.1$ there are 8 bands with $\kappa<1.5V_0$, 5 of them below the barrier top; for $\tau_1=0.05$ there are 15, 12 of them below it. The model reproduces the classification of the probes of Ref.~\cite{zhang2024} for $\tau_1=0.1$: a detuning $\Omega=7.23\pi$ lies in a band ($D=-0.135$) and $\Omega=7.63\pi$ in a gap ($D=-1.027$). The localized state reported in Ref.~\cite{zhang2024} for $\tau_1=0.05$, at $\kappa\tau_1^2/2=1.087$ (i.e., $\kappa=1.087V_0$), lies inside the allowed band $1.045\le\kappa/V_0\le1.142$ of the perfect train ($D=0.065$). It is therefore an Anderson-localized state and not a defect mode in a gap.

\subsection{Lyapunov spectra}

\begin{figure*}[t]
\includegraphics[width=\textwidth]{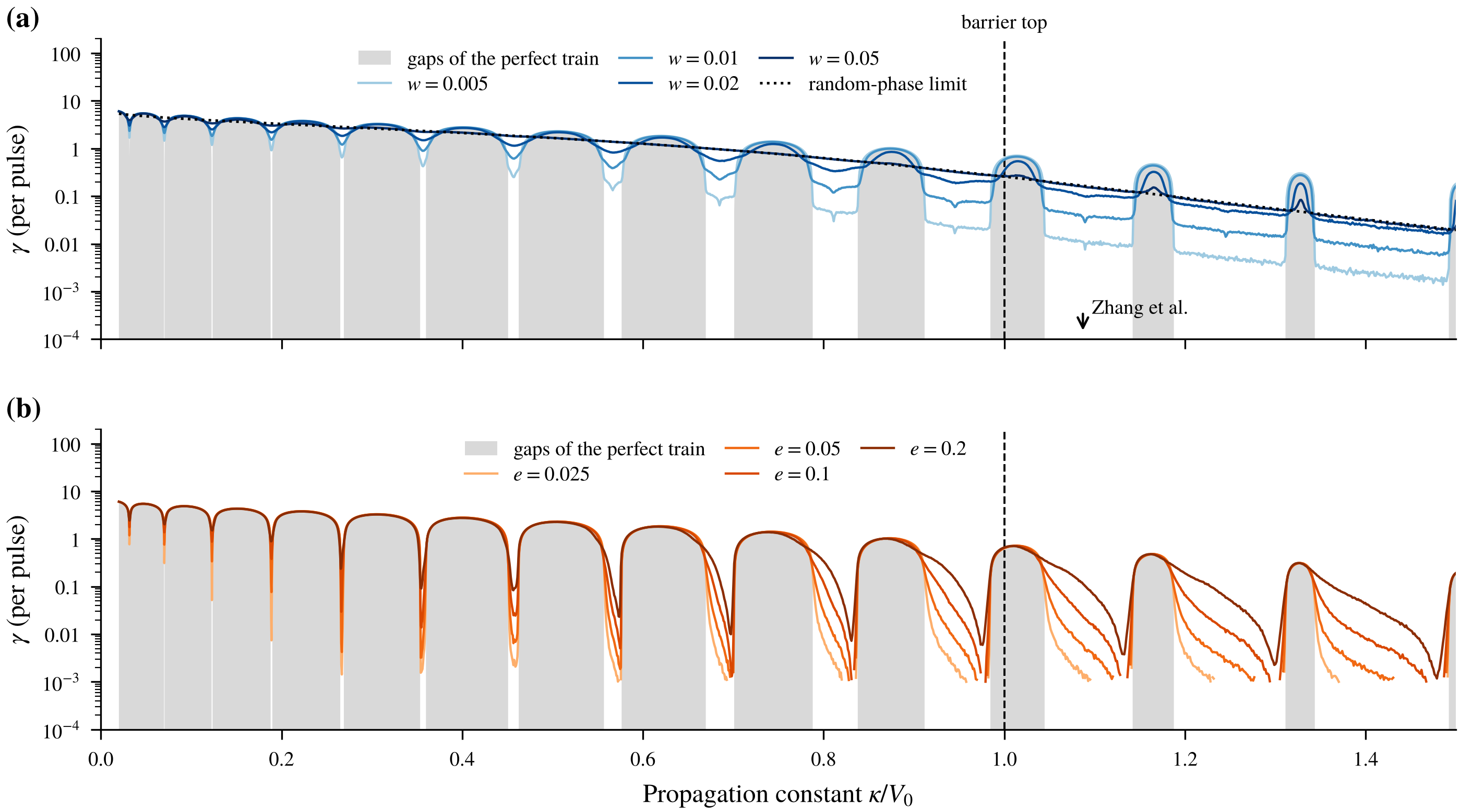}
\caption{Lyapunov exponent $\gamma=\xiloc^{-1}$ (per pulse) versus propagation constant for (a) timing jitter and (b) soliton-energy noise; $\tau_1=0.05$, $N=2000$, 32 realizations per curve. Points with $\langle-\ln T\rangle<4$ are omitted. Gray fill: gap attenuation $\gamma_0=\arccosh|D|$ of the perfect train (zero in bands). Dotted line in (a): random-phase limit $\gamma_{\rm rp}$, Eq.~\eqref{eq:grp}. Dashed line: barrier top. Arrow: $\kappa$ of the localized state of Ref.~\cite{zhang2024}.}
\label{fig:spectra}
\end{figure*}

Figure~\ref{fig:spectra} shows $\gamma(\kappa)$ for both noise types. Inside the gaps, $\gamma$ follows the gap attenuation of the perfect train; the median of $\gamma/\gamma_0$ is between 0.92 and 1.0 for all jitter strengths. Inside the bands, disorder opens localization: the median of $\gamma$ over band points is $1.0\times10^{-2}$, $3.7\times10^{-2}$, $0.10$ and $0.15$ for $w=0.005$, 0.01, 0.02 and 0.05, and $1.2\times10^{-3}$, $4.2\times10^{-3}$, $1.7\times10^{-2}$ and $7.7\times10^{-2}$ for $e=0.025$, 0.05, 0.1 and 0.2 (for $e=0.025$ about half of the band points have $\langle-\ln T\rangle<4$, so this median is only indicative). Within a band, $\gamma$ is smallest near the band center and grows toward the edges, where the group velocity vanishes.

For $w=0.05$ (the case of Ref.~\cite{zhang2024}), near the barrier top ($k\approx40$) the jitter shifts the phase $kd_m$ between neighboring barriers by up to 4~rad (1.7~rad rms). The band structure is then washed out completely, and $\gamma$ coincides with the random-phase limit~\eqref{eq:grp} over the whole spectrum: the median ratio is 0.998 and 90\% of the points lie between 0.89 and 1.12. At $\kappa=1.087V_0$ we obtain $\gamma=0.159$, against $\gamma_{\rm rp}=0.166$. Localization in this regime is thus the incoherent multiple scattering of independent barriers, and $\xiloc\approx 6$ pulses is set by $T_b$ alone. Energy noise, which leaves the barrier positions periodic, preserves the band structure even at $e=0.2$.

\subsection{Scaling with disorder strength}
\label{sec:scaling}

\begin{figure*}[t]
\includegraphics[width=\textwidth]{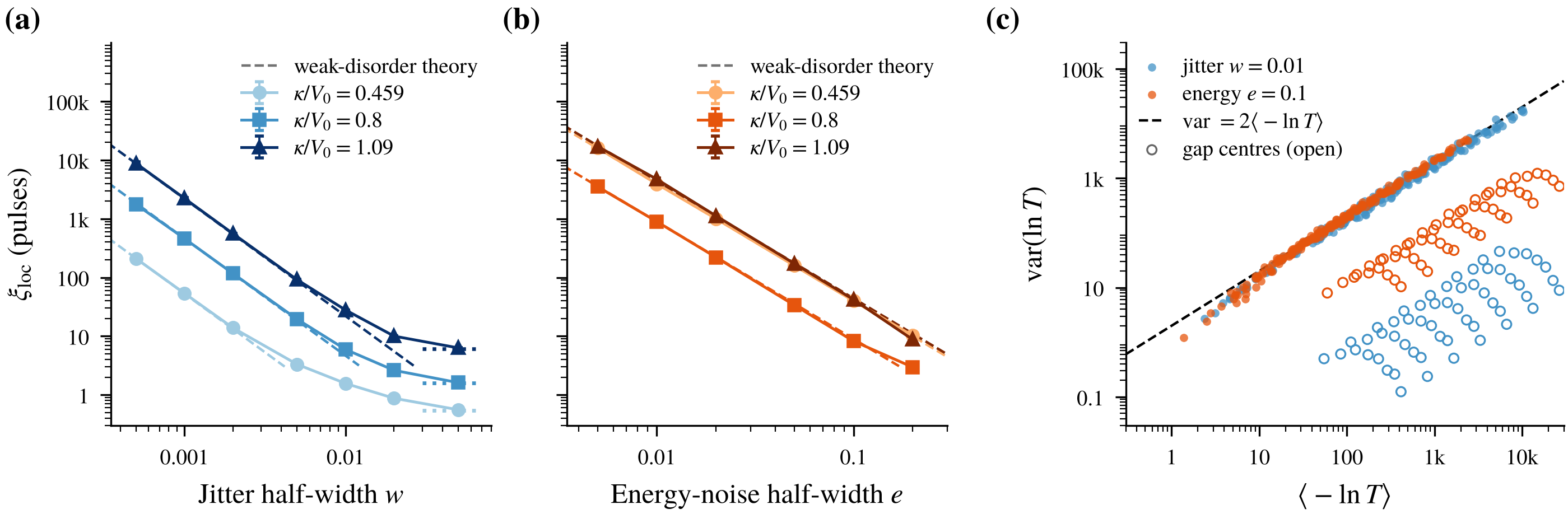}
\caption{Localization length versus the amplitude of (a) timing jitter and (b) energy noise, at $\kappa/V_0=0.459$ and $0.800$ (where $D=0.5$ in their bands) and at $1.087$; $N=10^5$, 48 realizations, error bars are standard errors. Dashed lines: weak-disorder theory, Eq.~\eqref{eq:gw} in (a) and Eq.~\eqref{eq:ge} in (b), where it gives $\xiloc\ge3$ pulses. Dotted segments in (a): random-phase limit $1/\gamma_{\rm rp}$. In (b) the curves for $\kappa/V_0=0.459$ and $1.087$ nearly coincide. (c) Variance versus mean of $-\ln T$ for 27 values of $\kappa$ in allowed bands (filled) and 8 gap centers (open), $N=64$ to 4096, 512 realizations, for $w=0.01$ and $e=0.1$. Dashed line: single-parameter scaling.}
\label{fig:scaling}
\end{figure*}

Figures~\ref{fig:scaling}(a) and \ref{fig:scaling}(b) show $\xiloc$ versus the disorder amplitude at three values of $\kappa$. At weak disorder both noise types give $\xiloc\propto w^{-2}$ or $e^{-2}$, the scaling expected for weak uncorrelated disorder, in which the Lyapunov exponent is proportional to the variance of the disorder~\cite{kramer1993,izrailev2012}. Fitted exponents lie between $-1.96$ and $-2.01$ (jitter with $w\le0.005$ and energy noise with $e\le0.02$). The one exception is jitter at $\kappa/V_0=0.459$, where the exponent over $w\le0.005$ is $-1.81$ because $\xiloc$ already falls to 3 pulses at $w=0.005$. The prefactors vary strongly with $\kappa$: for $w=10^{-3}$, $\xiloc = 54$, 461 and 2235 pulses at $\kappa/V_0=0.459$, 0.800 and 1.087. For strong jitter, $\xiloc$ approaches the random-phase limit (dotted). These prefactors follow from second-order perturbation theory, which is derived step by step and checked numerically in the Supplemental Material~\cite{supplemental}. Between neighboring barriers the probe is a superposition of plane waves $e^{\pm ik(\tau-\tau_m)}$, and each barrier acts through its transmission and reflection amplitudes, $t_b$ and $r_b$; for a symmetric barrier $r_b/t_b$ is imaginary, and the periodic train has $\cos q=\cos(k+\varphi_b)/|t_b|$, with $\varphi_b=\arg t_b$. To second order, with a uniform phase between the two Bloch waves, $\gamma=\langle|b_m|^2\rangle/2$, where $b_m$ is the amplitude with which the perturbation of barrier $m$ scatters one Bloch wave into the other. A shift $x_m$ multiplies $r_b$ by $e^{-2ikx_m}$, and all factors of the Bloch phase cancel:
\begin{equation}
\gamma=2k^2\langle x_m^2\rangle\frac{R_b}{T_b}=\frac{2k^2w^2}{3}\,\frac{\cosh^2\!\left(\pi\sqrt{U-1/4}\right)}{\sinh^2(\pi k\tau_1)},
\label{eq:gw}
\end{equation}
with $R_b/T_b=|r_b/t_b|^2$ from Eq.~\eqref{eq:Tb}. For $\delta$ barriers this is Eq.~(8.39) of Ref.~\cite{izrailev2012} for independent positions: neighboring spacings are then anticorrelated, and their spectrum at $2q$, $2\sin^2q$, cancels the $1/\sin^2q$ of that equation. The prefactor falls as $e^{-2\pi k\tau_1}$, as the reflectance of one barrier does, which is why $\xiloc$ changes by orders of magnitude between bands. An energy change $\varepsilon_m$ leaves the barrier in place and changes its width to $\tau_1/(1+\varepsilon_m)$ at fixed $U$, and with it $|t_b|$ and $\varphi_b$. With $\sinh\eta=|r_b/t_b|$, $\psi=k+\varphi_b$ (so that $\cos q=\cosh\eta\cos\psi$) and primes for derivatives with respect to $k\tau_1$,
\begin{equation}
\gamma=\frac{\langle\varepsilon_m^2\rangle(k\tau_1)^2}{2\sin^2q}\left(\eta'\sin\psi-\varphi_b'\sinh\eta\cos q\right)^2 .
\label{eq:ge}
\end{equation}
Unlike Eq.~\eqref{eq:gw}, Eq.~\eqref{eq:ge} grows as $1/\sin^2q$ toward the band edges, and it vanishes where the two terms in brackets cancel. This happens inside five of the eight bands between 0.27 and $1.09V_0$, at $q=0.84\pi$ and $0.86\pi$ in the bands at 0.81 and $1.09V_0$; near these points energy noise barely localizes the probe (within $0.04\pi$ of them, $\xiloc>1.6\times10^4$ pulses for $e=0.02$, against $7\times10^2$ to $1.3\times10^3$ at the band centers). In Fig.~\ref{fig:scaling} (dashed lines), Eqs.~\eqref{eq:gw} and \eqref{eq:ge} agree with the transfer matrices within 5\% for $w\le0.002$ and within two standard errors for $e\le0.02$. Scans of the bands at 0.46, 0.81 and $1.09V_0$ ($w=10^{-3}$, $e=0.02$, $N=10^5$, 64 realizations) confirm them, away from the band center, within 7\% for jitter between $q=0.1\pi$ and $0.9\pi$ and within 5\% for energy noise between $0.2\pi$ and $0.7\pi$; closer to the band edges Eq.~\eqref{eq:ge} overestimates $\gamma$, by up to a factor of 2.6 at $q=0.05\pi$. At the band center, $q=\pi/2$, the phase distribution is not uniform and perturbation theory fails~\cite{kramer1993,kappus1981}. There the numerical $\gamma$ is 0.29 to 0.58 of Eq.~\eqref{eq:gw} for $w=5\times10^{-4}$ to $2\times10^{-3}$, the deviation growing as $w$ decreases, a much stronger anomaly than the 9\% of the Anderson model~\cite{kappus1981}, and 0.83 to 0.96 of Eq.~\eqref{eq:ge} for $e\ge0.02$. The anomaly is confined to a window of width of order $\gamma$ around $\pi/2$: at $q=0.49\pi$ and $0.51\pi$, Eq.~\eqref{eq:gw} holds within 5\% wherever $\gamma<0.005$.

For equal relative amplitudes, timing jitter is much more effective than energy noise. At $\kappa=1.087V_0$, $w=0.01$ gives $\xiloc=28$ pulses, whereas $e=0.01$ gives $\xiloc=4.7\times10^3$; at $w=e=0.05$ the values are 6.3 and 173 pulses. Equations~\eqref{eq:gw} and \eqref{eq:ge} give the reason: a jitter $x_m$ changes the phase of the barrier reflection by $2kx_m$, with $2k\approx83$, whereas energy noise changes the reflection amplitude and phase of each barrier only through its width $\tau_1/(1+\varepsilon_m)$.

\subsection{Transmission statistics}
\label{sec:sps}

Figure~\ref{fig:scaling}(c) tests single-parameter scaling. In the allowed bands, $\mathrm{var}(\ln T)$ follows $-2\langle\ln T\rangle$ over four decades. At $N=4096$ the ratio $\mathrm{var}(\ln T)/\langle-\ln T\rangle$ has a median of 1.82 (range 1.50--2.37) for $w=0.01$ and 2.09 (1.76--2.39) for $e=0.1$. At the gap centers the ratio is 0.003 (jitter) and 0.09 (energy noise): transmission there is deterministic tunneling with small fluctuations. The criterion of Deych \textit{et al.}~\cite{deych2000} tells where the ratio approaches 2: single-parameter scaling needs $\xiloc\gg l_s=1/|\sin(\pi\mathcal{N})|$, where $\mathcal{N}$ is the integrated density of states per pulse. The length $l_s$ is one pulse spacing at the band centers, grows toward the band edges and diverges in the gaps. We mapped the ratio at $N=4096$ (512 trains) for 40 values of $\kappa$ in each of the eight bands between 0.27 and $1.14V_0$ and 12 in each gap between them, with $\mathcal{N}$ from the rotation number of the disordered trains (Sec.~\ref{sec:methods}). Binned by $\xiloc/l_s$, the median ratio for $w=0.01$ is 0.01 below 0.3 (all in gaps), 1.58 between 0.3 and 1, 1.76 between 1 and 3, 1.93 between 3 and 10, and 1.96 between 10 and 30; for $e=0.1$ it is 0.06 below 0.3, 2.2 to 2.3 between 0.3 and 3, 2.10 between 3 and 10, and 2.00 between 10 and 30. Single-parameter scaling thus holds within a few percent once $\xiloc\gtrsim10\,l_s$; closer to the band edges the variance falls below its scaling value for jitter and rises above it for energy noise. Everywhere $P(\ln T)$ is Gaussian within the precision of 512 trains: in every bin the median skewness and excess kurtosis, in absolute value, are at most 0.10 and 0.18, as expected from sampling alone.

\subsection{Time-domain localization}
\label{sec:td}

\begin{figure}[t]
\includegraphics[width=\columnwidth]{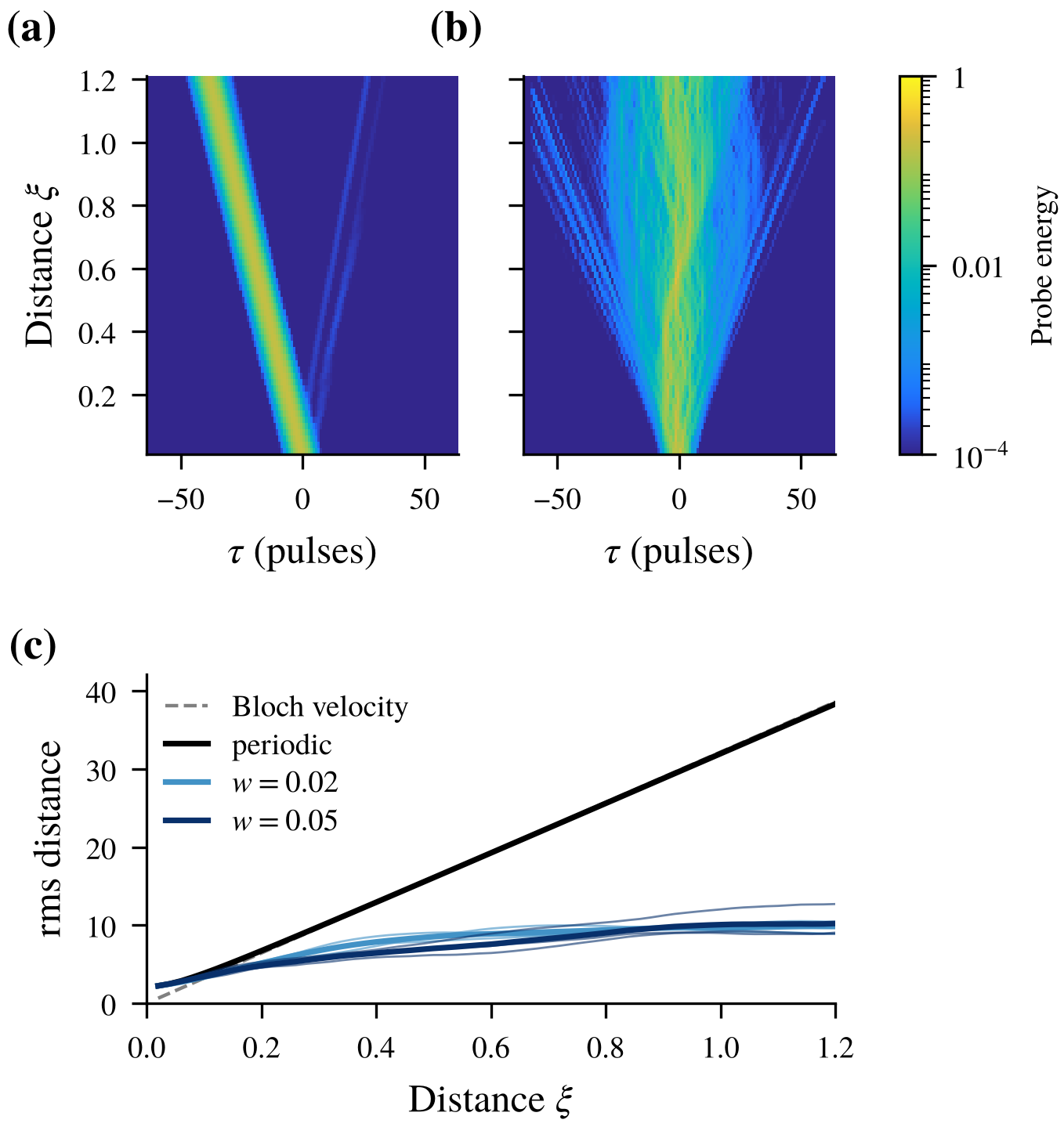}
\caption{Split-step propagation of a Bloch wave packet at $\kappa=1.087V_0$ ($\sigma_0=3$), launched at $\tau=0$. (a), (b) Probe energy in each pulse interval for a periodic train and for jitter $w=0.05$ (one realization). (c) rms distance from the launch point; thin lines: single realizations, thick lines: mean of three. Dashed: Bloch group velocity from the band structure.}
\label{fig:timedomain}
\end{figure}

Figure~\ref{fig:timedomain} confirms the transfer-matrix picture with an independent method. In the periodic train the packet moves at 31.8 pulses per unit $\xi$, within 1.2\% of the Bloch group velocity 32.2 obtained from Fig.~\ref{fig:bands}. Its rms distance from the launch point reaches 38 pulses at $\xi=1.2$. With jitter, the probe stops spreading: for $w=0.02$ and $0.05$ the rms distance levels off at about 10 pulses (mean of three realizations: 9.8 and 10.2 at $\xi=1.2$). The packet covers a range of $\kappa$ in which $\xiloc$ varies, so this distance is not equal to $\xiloc$ at the central $\kappa$.

\begin{figure}[t]
\includegraphics[width=\columnwidth]{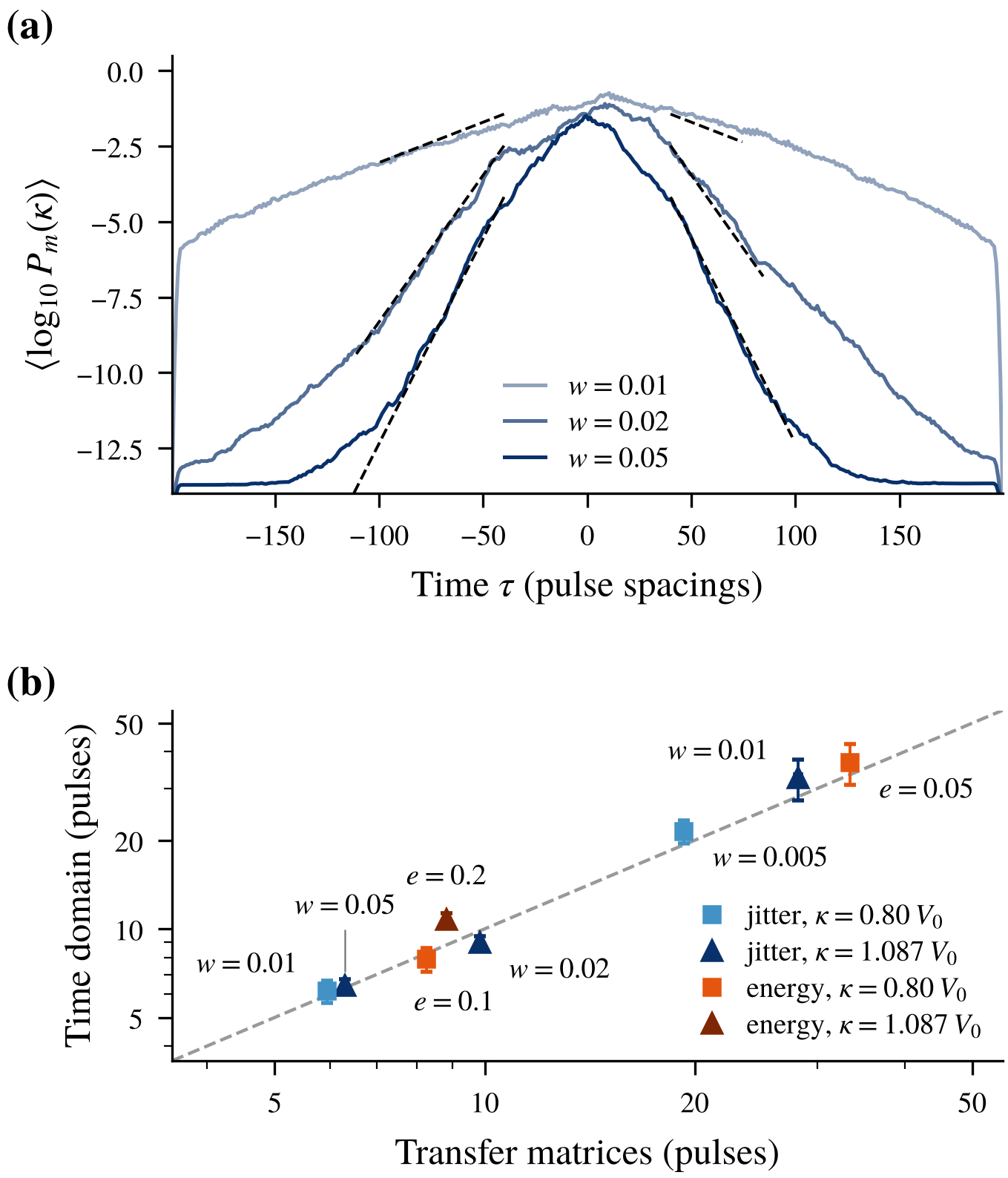}
\caption{Localization length from the time domain. (a) Mean logarithm of the probe energy per pulse interval, projected on the eigenstates at $\kappa=1.087V_0$ [Eq.~\eqref{eq:proj}, $\xi_{\max}=10$], for jitter $w=0.01$, 0.02 and 0.05 (light to dark); packet width $\sigma_0=10$, 24 realizations each. Dashed: straight-line fits over the converged range, from $4\sigma_0$ outward. (b) $\xiloc$ from such fits against the transfer-matrix value at the same $\kappa$ and disorder ($N=2\times10^4$, 32 realizations), on logarithmic axes, for the three cases of (a) and, also with 24 realizations, for $\kappa=0.80V_0$ with $w=0.005$ and 0.01 and with energy noise $e=0.05$ and 0.10 ($\xi_{\max}=28$ for $w=0.005$ and $e=0.05$), and for $\kappa=1.087V_0$ with $e=0.20$. Colors and symbols as in Fig.~\ref{fig:scaling}: blue, timing jitter; orange, energy noise; squares, $\kappa=0.80V_0$; triangles, $\kappa=1.087V_0$; each point is labeled with its noise amplitude. Bars: standard errors, for the time domain from the spread of the slopes fitted to each realization; those of the transfer matrices are smaller than the symbols. Dashed: equality.}
\label{fig:tdlinear}
\end{figure}

\begin{figure*}[t]
\includegraphics[width=\textwidth]{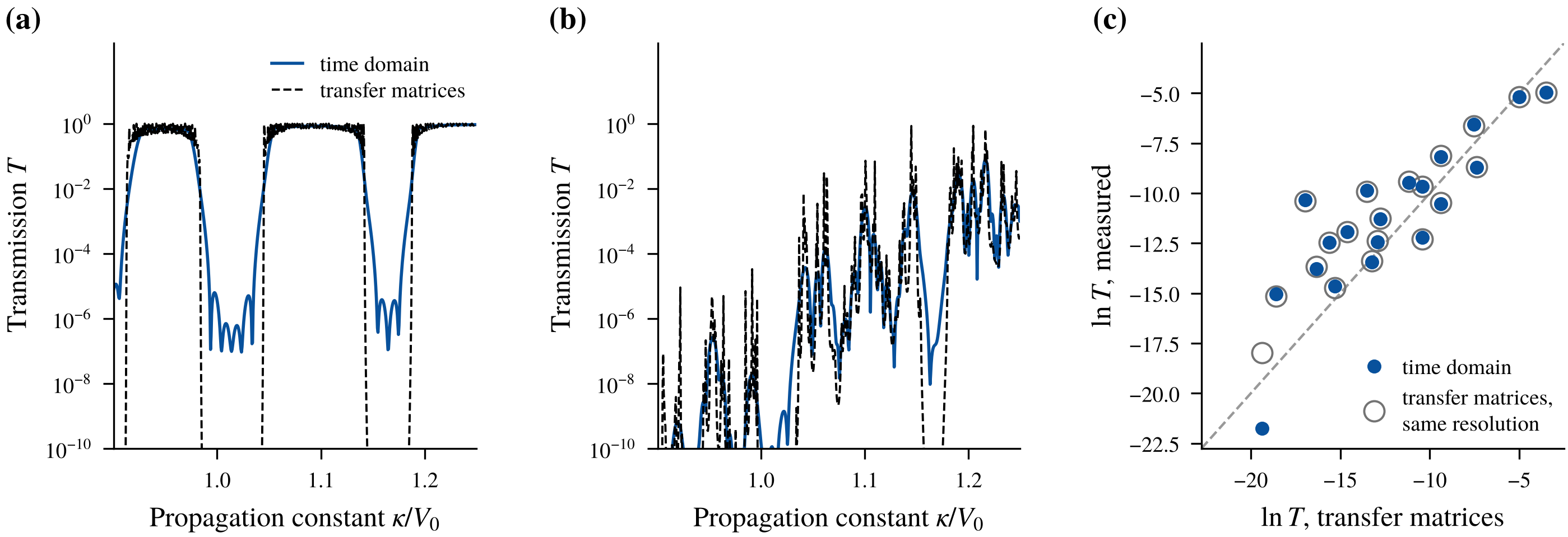}
\caption{Simulated transmission measurement. A short probe pulse whose spectrum covers $0.9\le\kappa/V_0\le1.25$ crosses a frozen train of 50 pulses; $T(\kappa)$ follows from the Fourier transform along $\xi$ of the field at a detector after the train (record length $\xi_{\max}=3.69$, resolution $2\pi/\xi_{\max}=2.1\times10^{-3}V_0$). (a) Periodic train and (b) one train with jitter $w=0.02$; solid: time domain, dashed: transfer matrices. (c) $\ln T$ at $\kappa=1.087V_0$ for 20 trains with $w=0.02$: time domain (dots) and the transfer-matrix transmission passed through the same record (rings), against the exact transfer-matrix value. Dashed: equality.}
\label{fig:experiment}
\end{figure*}

Figure~\ref{fig:tdlinear} makes the comparison quantitative with spectrally narrower packets ($\sigma_0=10$) propagated about eight times farther. Projecting the field on the eigenstates at $\kappa=1.087V_0$ [Eq.~\eqref{eq:proj}] is essential: the plain time-averaged profile decays with apparent lengths of 44, 56 and 85 pulses for $w=0.01$, 0.02 and 0.05, in the wrong order, because the long tails of eigenstates at other $\kappa$ dominate it. The projected profiles fall by 5 to 12 decades across the window [Fig.~\ref{fig:tdlinear}(a)], and their exponential tails give $\xiloc=32.5\pm5.2$, $8.9\pm0.5$ and $6.4\pm0.3$ pulses, against $28.1\pm0.3$, $9.85\pm0.04$ and $6.31\pm0.02$ pulses from the transfer matrices [Fig.~\ref{fig:tdlinear}(b)]. The differences, $+16\%$, $-9\%$ and $+1\%$, lie within 1.8 standard errors. The time-domain estimate is limited by statistics: $\ln P_m$ of a single realization fluctuates by several units at distances of a few $\xiloc$, as expected from single-parameter scaling, so with 24 realizations the standard error is 16\% for $w=0.01$ and 5 to 6\% for the two shorter lengths. Moving the start of the fit between $3.5\sigma_0$ and $5\sigma_0$, or the floor between $10^{-9}$ and $10^{-11}$, changes $\xiloc$ by at most 8\%. Five more cases test another band and energy noise [Fig.~\ref{fig:tdlinear}(b)]. At $\kappa=0.80V_0$ the time domain gives $6.1\pm0.5$ pulses for $w=0.01$ and $7.9\pm0.7$ for $e=0.10$, against $5.94\pm0.02$ and $8.24\pm0.03$ from the transfer matrices ($+3\%$ and $-4\%$). Weaker disorder there gives longer localization lengths, which take longer to resolve: the packet moves at 15 pulses per unit $\xi$, half as fast as at $\kappa=1.087V_0$, and with $\xi_{\max}=10$ the projected profiles converge only to $|m|\approx60$. Propagated to $\xi_{\max}=28$, the cases $w=0.005$ and $e=0.05$ meet the convergence criterion, and the time domain gives $21.5\pm1.9$ and $36.7\pm5.8$ pulses against $19.29\pm0.09$ and $33.4\pm0.3$ ($+11\%$ and $+10\%$, within 1.1 standard errors). At $\kappa=1.087V_0$ with $e=0.20$, the strongest disorder tested, it gives $10.7\pm0.6$ against $8.82\pm0.04$: $+22\%$, or 3.3 standard errors, the only deviation beyond two. This case is also the most sensitive to the fit: moving its start or the floor as above gives between 9.4 and 10.8 pulses.

\subsection{Simulated transmission measurement}
\label{sec:experiment}

Figure~\ref{fig:experiment} shows what a transmission measurement would record. For the periodic train [Fig.~\ref{fig:experiment}(a)] the measured $T(\kappa)$ follows the transfer matrices, with a median deviation of 0.07 decades where $T>10^{-4}$; in the gaps it levels off near $10^{-7}$, the dynamic range left by the finite record. For jittered trains the deviation from the exact $T$ is larger, 0.43 decades (median, $T>10^{-4}$), because the narrow transmission resonances of a disordered sample are averaged over the resolution $2\pi/\xi_{\max}$ [Fig.~\ref{fig:experiment}(b)]. This is not a numerical error. The exact transmission passed through the same record agrees with the simulated measurement to 0.01 decades for $T>10^{-4}$, 0.016 decades for $10^{-6}<T<10^{-4}$ and 0.075 decades for $10^{-8}<T<10^{-6}$; only below about $10^{-8}$ does the noise floor of the split-step simulation take over. Longer records reduce the difference from the exact $T$ only slowly: in a test with four of the trains, doubling and tripling $\xi_{\max}$ reduced the rms of $\ln(T_{\rm meas}/T)$ over the band from 2.35 to 1.67 and 1.34, roughly as $\xi_{\max}^{-1/2}$.

The resolution also shapes the statistics. Figure~\ref{fig:experiment}(c) collects $\ln T$ at $\kappa=1.087V_0$ over 20 trains. For 19 of them the measured value agrees with the exact transmission seen through the same record to within 0.13 (rms 0.06); the exception, measured at $T\approx3\times10^{-10}$, lies below the noise floor. Over these 19 trains, the finite record raises $\langle\ln T\rangle$ from $-11.8$ to $-10.6$ and halves its variance, from 16.9 to 8.6. A shot-to-shot test of single-parameter scaling therefore needs a resolution finer than the spacing of the transmission resonances, that is, a propagation distance long compared with the dwell time of the probe in the train, or an analysis that includes the resolution, as done here.

\subsection{Evolving pump: loss, third-order dispersion and Raman scattering}
\label{sec:pump}

\begin{figure*}[t]
\includegraphics[width=\textwidth]{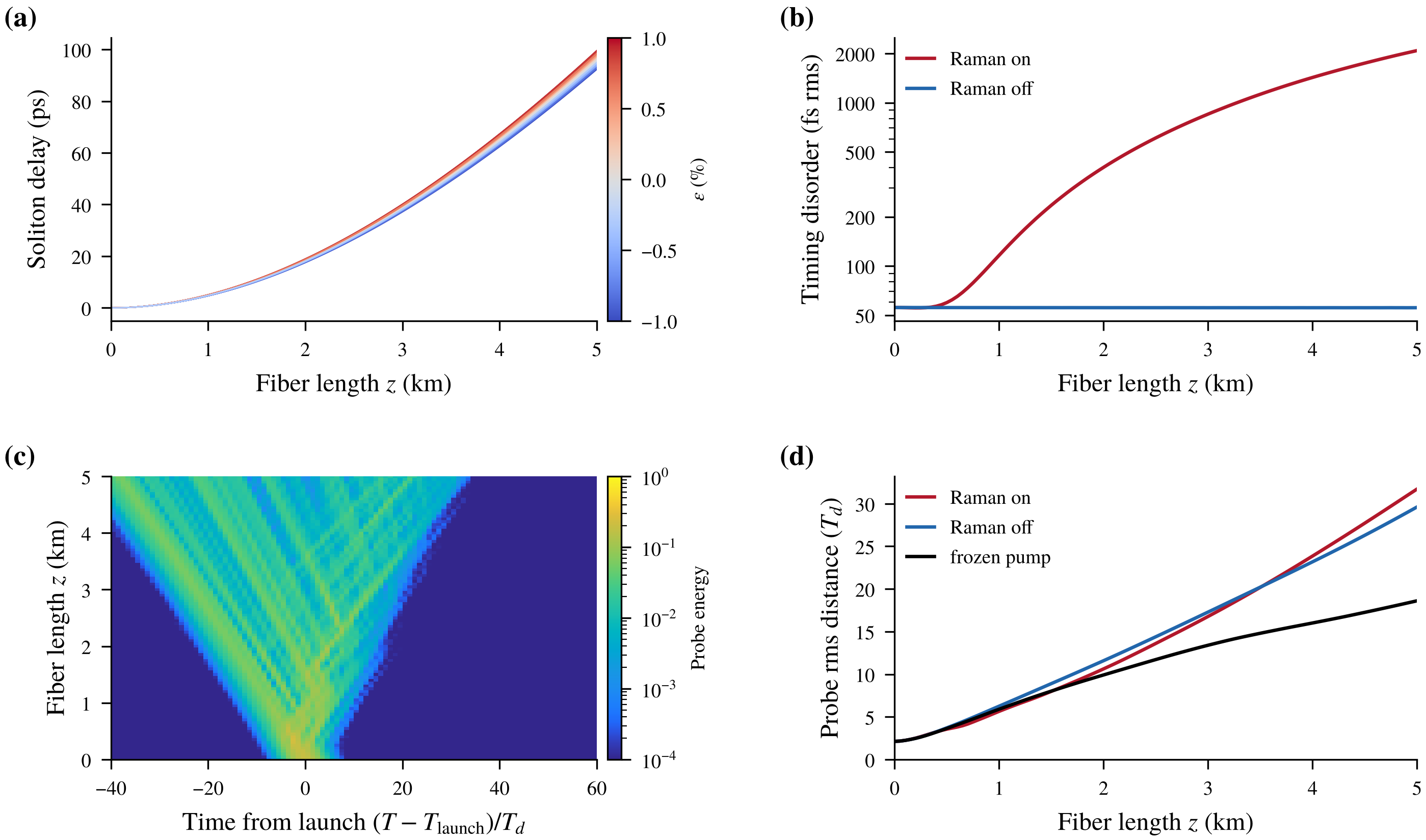}
\caption{Evolving pump in physical units [Eq.~\eqref{eq:gnlse}]: 64 solitons with $T_1=0.5$~ps and $T_d=10$~ps, jitter $\pm100$~fs, energy spread $\pm1\%$, $\alpha=0.2$~dB/km, $\beta_3=0.1$~ps$^3$/km, $T_R=3$~fs. (a) Delays of the solitons with the Raman term (one realization), colored by their initial energy deviation $\varepsilon$. (b) Timing disorder, the rms departure of the soliton positions from a regular lattice, with and without the Raman term. (c) Probe energy in each pulse interval (Raman term included, realization of panel a), in the frame of the pump train. (d) rms distance of the probe from its launch point in the train frame, for the evolving pump with and without the Raman term and for the pump frozen at its launch shape. (b) and (d): mean of four realizations.}
\label{fig:pump}
\end{figure*}

The results above assume a grating frozen in the frame of the pump. Figure~\ref{fig:pump} relaxes this assumption with the model of Sec.~\ref{sec:splitstep} [Eq.~\eqref{eq:gnlse}]. The Raman term delays every soliton through its self-frequency shift, observed in Ref.~\cite{mitschke1986} and explained in Ref.~\cite{gordon1986} (see also Sec.~5.5.4 of Ref.~\cite{agrawalNFO}); at 5~km the mean delay is 96~ps, against 128~ps without loss, because loss widens the solitons and slows the shift. The shift scales as $T_1^{-4}$, that is, as the fourth power of the soliton energy, so the $\pm1\%$ energy noise turns into a spread of delays of 7~ps at 5~km [Fig.~\ref{fig:pump}(a)]. The timing disorder of the lattice grows from 56~fs (rms) at launch to 0.12~ps at 1~km, 0.40~ps at 2~km, 0.85~ps at 3~km and 2.1~ps at 5~km [Fig.~\ref{fig:pump}(b)]; without the Raman term it keeps its launch value. Neighboring solitons approach to within 4.1~ps and, beyond about 4.5~km, exchange a few percent of their energy (up to 10\% at 5~km).

In the frozen pump the spreading of the probe slows down [Fig.~\ref{fig:pump}(d)]: its rms distance reaches $18.6\pm1.3\,T_d$ at 5~km ($\xi=1$; mean and standard error over four realizations), as it begins to explore its localization length, about 28 pulses for this noise. In the evolving pump the probe spreads almost linearly, to $29.6\pm0.8\,T_d$ without and $31.7\pm0.4\,T_d$ with the Raman term. Two effects contribute. First, loss widens the solitons adiabatically: over 5~km their energy falls by 21\%, their width grows by 26\% and their peak power falls by 37\%. At fixed probe frequency the reflection of each barrier falls steeply with its width [Eq.~\eqref{eq:Tb}]; at $\kappa=1.087V_0$, for instance, the single-barrier reflection drops from 0.28 to 0.013 when $\tau_1$ grows by 26\%. In a lossless fiber without the Raman term, the probe spreads as in the frozen pump ($18.8$ against $18.6\,T_d$ at 5~km; paired difference $0.2\pm0.1\,T_d$ over the same four realizations). Second, the timing disorder created by the Raman shift changes the grating along the fiber; in a lossless fiber with the Raman term, it alone raises the rms distance to $27.4\pm0.6\,T_d$. For these parameters, the localization of the frozen grating therefore holds only over the first one or two kilometers, before the probe has explored its localization length. The evolution of the pump also matters in recent trapping experiments in a 5-km fiber~\cite{torres2026}. Observing temporal Anderson localization thus calls for a shorter localization length (a larger, controlled jitter), loss compensation, or wider solitons, whose self-frequency shift is 16 times slower for $T_1=1$~ps. Section~\ref{sec:discussion} tests these options (Fig.~\ref{fig:design}).

\subsection{Kerr nonlinearity of the probe}
\label{sec:kerr}

For a strong probe, $g\neq0$ in Eq.~\eqref{eq:norm}. Because the probe is in the normal-dispersion regime, its Kerr term enters the Schr\"odinger mapping as a repulsive nonlinearity that raises the local propagation constant by $g|u|^2$. We measure its strength by $\eta=g\max|u(\xi=0)|^2$; for the fiber of Sec.~\ref{sec:pump}, $\eta=1$ corresponds to a probe peak power of 0.15~W.

\begin{figure}[t]
\includegraphics[width=\columnwidth]{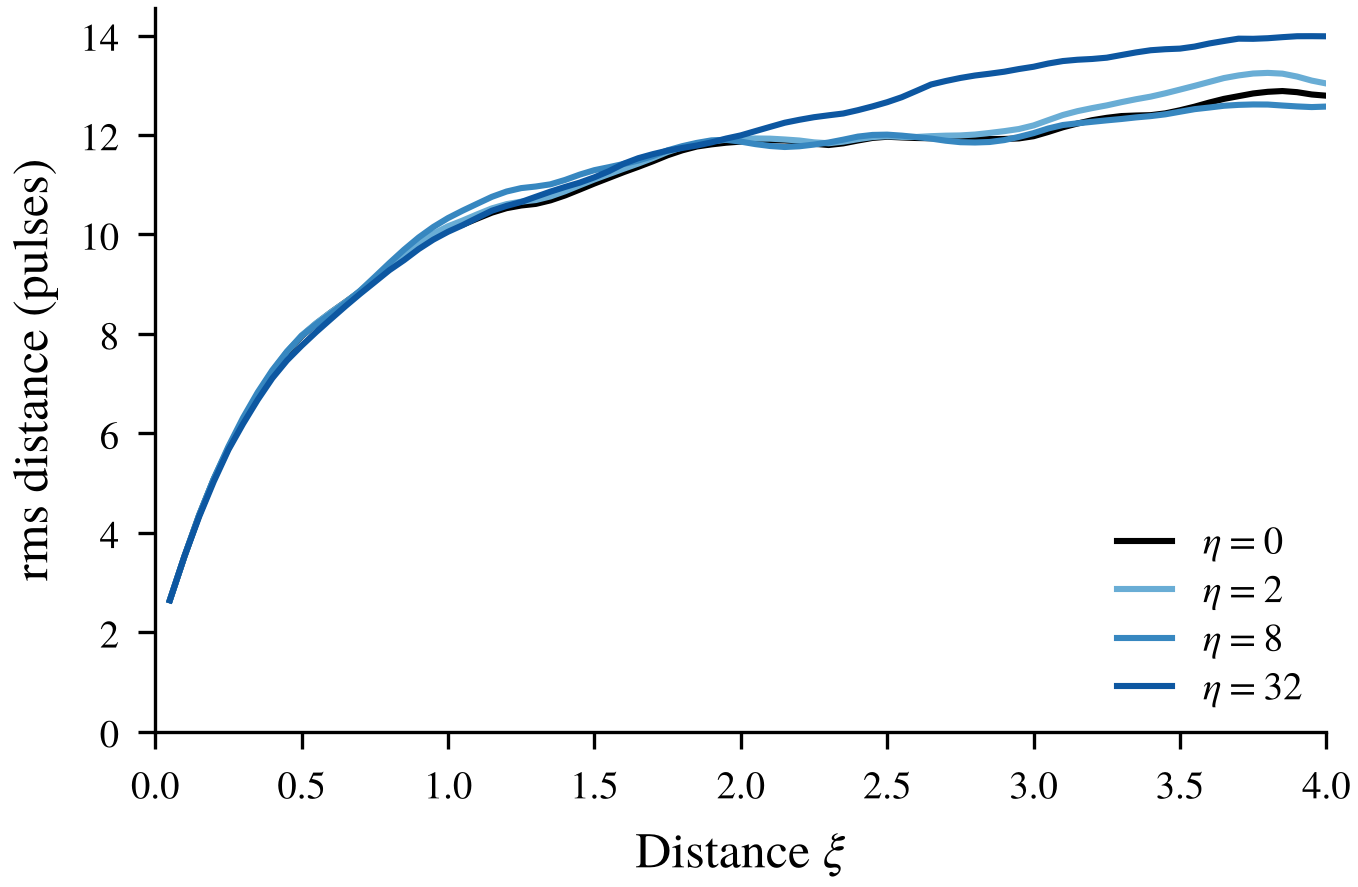}
\caption{Kerr nonlinearity of the probe: rms distance from the launch point of a packet at $\kappa=1.087V_0$ ($\sigma_0=3$) in trains with jitter $w=0.02$, for Kerr strengths $\eta=g\max|u(\xi=0)|^2=0$, 2, 8 and 32; mean over 24 trains, the same for every $\eta$.}
\label{fig:kerr}
\end{figure}

Figure~\ref{fig:kerr} shows a packet at $\kappa=1.087V_0$ in trains with jitter $w=0.02$, with the same trains for every $\eta$, so that differences are paired. At $\xi=4$ the rms distance is $12.8\pm0.5$ pulses for $\eta=0$ and changes by $+0.25\pm0.15$, $-0.2\pm0.5$ and $+1.2\pm0.5$ pulses for $\eta=2$, 8 and 32. Only the strongest nonlinearity enlarges the localized cloud measurably, by $9\pm4\%$, and the difference appears only between $\xi=2$ and 3. Over this distance (20~km for the fiber of Sec.~\ref{sec:pump}) the spreading slows down for every $\eta$, from more than four pulses per unit $\xi$ before $\xi=1$ to between 0.1 and 1.4 beyond $\xi=2$; whether it continues, as in the subdiffusive spreading predicted for nonlinear disordered lattices at long times, with a second moment that grows roughly as the 1/3 power of the evolution variable (here $\xi$)~\cite{pikovsky2008,flach2009}, would require much longer propagation. Up to $\eta=8$, a peak power of 1.2~W in that fiber, the rms distance changes by less than 2\%, within two standard errors of zero, so the linear results above apply; at $\eta=32$, about 5~W, it grows by 9\%.

\subsection{Quasiperiodic soliton trains}
\label{sec:qp}

\begin{figure}[!t]
\centering
\includegraphics[width=\columnwidth]{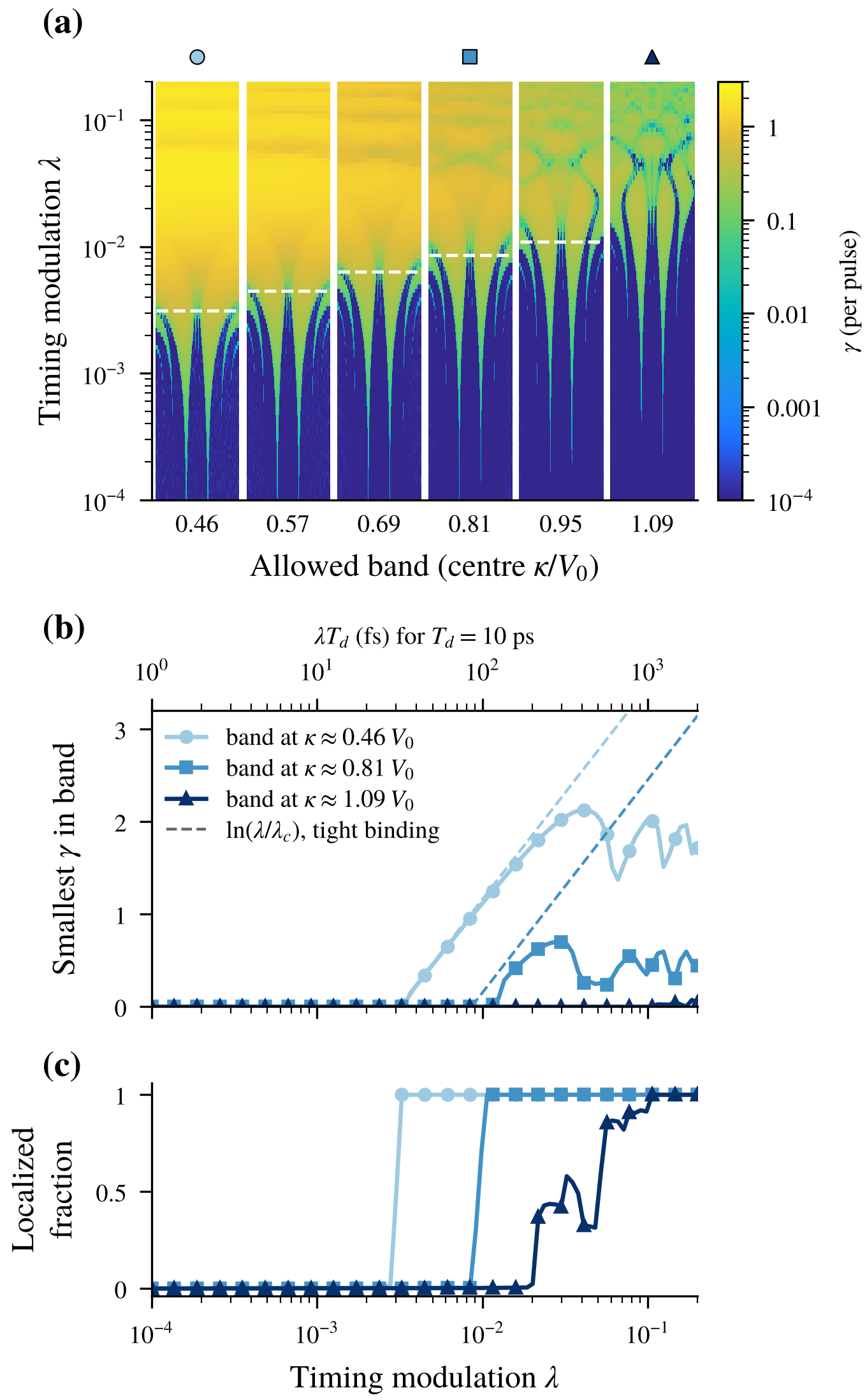}
\caption{Aubry--Andr\'e timing, pulse centers $m+\lambda\cos(2\pi\nu m+\phi)$ with $\nu=(\sqrt5-1)/2$ ($\tau_1=0.05$, $C_x=2$); transfer matrices over $N=10^4$ pulses, 400 values of $\kappa$ per band, $\phi=0.7$. (a) Lyapunov exponent $\gamma$ (per pulse) in the six allowed bands between $0.45V_0$ and $1.14V_0$, labeled by their centers. Within each band the horizontal position is the Bloch phase $q/\pi$ of the periodic train, that is, its integrated density of states. Below the transition, the thin streaks with $\gamma>0$ are minigaps of the quasiperiodic spectrum. White dashes: tight-binding threshold, Eq.~\eqref{eq:lamc}, for the bands below the barrier top. Symbols mark the bands of (b) and (c), which contain the three values of $\kappa$ of Fig.~\ref{fig:scaling}. (b) Smallest $\gamma$ in each band, with $\ln(\lambda/\lambda_c)$ dashed; top axis, $\lambda T_d$ for $T_d=10$~ps. (c) Fraction of the states of each band that are localized ($\gamma>10^{-3}$): each $\kappa$ is weighted by the integrated density of states of the quasiperiodic train (rotation number over 2000 pulses) and counted only if its two neighbors are also localized.}
\label{fig:qp}
\end{figure}

A deterministic modulation of the timing localizes the probe only above a threshold. With the Aubry--Andr\'e timing of Sec.~\ref{sec:disorder}, the spacing between pulses $m$ and $m+1$, $s_m=1+x_{m+1}-x_m=1-2\lambda\sin(\pi\nu)\sin(2\pi\nu m+\pi\nu+\phi)$, carries the same incommensurate modulation. In a band well below the barrier top the probe is bound between neighboring barriers and tunnels through them, which makes a tight-binding chain with one site per spacing: the site energy $E_0(s_m)$ depends on the width of its well, and the hopping, $W/4$, follows from the band width $W$ of the periodic train. To first order in $\lambda$, and neglecting the change of the hopping, the site energies are $E_0+(dE_0/ds)(s_m-1)$ and the chain is the Aubry--Andr\'e model. All its states are extended while the amplitude of the site modulation is below twice the hopping, and all are localized above it, with $\gamma=\ln(\lambda/\lambda_c)$ for every state~\cite{aubry1980}. The threshold is
\begin{equation}
\lambda_c=\frac{W}{4\sin(\pi\nu)\,|dE_0/ds|}.
\label{eq:lamc}
\end{equation}
We take $W$ and $dE_0/ds$ from the periodic train; $dE_0/ds$ lies between $-1.8E_0$ and $-2.0E_0$, close to the value $-2E_0$ of a particle in a box. This gives $\lambda_c=3.1\times10^{-3}$, $4.5\times10^{-3}$, $6.3\times10^{-3}$ and $8.6\times10^{-3}$ for the bands centered at 0.46, 0.57, 0.69 and $0.81V_0$: the threshold rises with $\kappa$ because $W$ grows faster than $E_0$.

Figure~\ref{fig:qp} tests these predictions with transfer matrices over $N=10^4$ pulses, for 400 values of $\kappa$ in each of the six allowed bands between $0.45V_0$ and $1.14V_0$. A single train suffices: $\gamma$ does not depend on $\phi$ (over three phases it changes by a median of $7\times10^{-4}$ of its value, and by at most 4\% for values of $\kappa$ inside minigaps at $\lambda<10^{-3}$). In Fig.~\ref{fig:qp}(a), $\gamma$ vanishes below the transition except in thin streaks. These are minigaps of the quasiperiodic spectrum: a wave at such a $\kappa$ decays, but no state lies there. In the four lower bands the whole band turns localized close to the tight-binding threshold (white dashes), and the smallest $\gamma$ in the band [Fig.~\ref{fig:qp}(b)] then follows $\ln(\lambda/\lambda_c)$, within 6\% between $1.5\lambda_c$ and $6\lambda_c$ in the band at $0.46V_0$ and within 14\% in the band at $0.57V_0$. Higher up, where $W/E_0$ reaches 6\%, it falls below this law, by 15 to 40\% at $0.69V_0$ and by 30 to 86\% at $0.81V_0$.

Counting states rather than values of $\kappa$ needs the density of states. By the Sturm oscillation theorem, the number of zeros per pulse of the transfer-matrix solution (its rotation number), which we follow through every window and free segment, is the integrated density of states (IDS); for the periodic train it reproduces $q/\pi$ in every band to $3\times10^{-3}$. We weight each $\kappa$ by the IDS between its neighbors on the grid and count it as localized ($\gamma>10^{-3}$, that is, $\xiloc<1000$ pulses) only if both neighbors are too, which keeps the samples beside a minigap from being counted. In the four lower bands the localized fraction [Fig.~\ref{fig:qp}(c)] rises from below 1\% to 1 within a factor of 1.3 in $\lambda$, and every state is localized from $\lambda/\lambda_c=1.04$, 1.08, 1.14 and 1.24, respectively: as in the Aubry--Andr\'e model, the states of a band localize together. The two upper bands behave differently. In the band at $0.95V_0$, whose top approaches the barrier top, 70\% of the states are localized at $1.3\lambda_c$ ($\lambda_c=1.1\times10^{-2}$), but the others stay extended up to $2.7\lambda_c$, and some delocalize again at 4 to $5\lambda_c$. In the band above the barrier top ($1.09V_0$), the localized fraction rises from 0.37 at $\lambda=0.022$ to 1 only at $\lambda=0.106$, and not monotonically: it falls back to about 0.3 between $\lambda=0.04$ and 0.05. Over these ranges localized and extended states coexist in the same band, separated by mobility edges. The continuous $\sech^2$ lattice is not self-dual: a shift of a pulse changes the tunneling through it as well as the energies of the wells on both sides, and above the barrier top the probe is no longer bound between barriers. Aubry and Andr\'e found that a chain that is not self-dual, with the potential $\cos x+\cos 3x$, has localized and extended states at different energies, so that localization sets in progressively as the strength of the potential grows~\cite{aubry1980}. A single soliton train shows both behaviors, the self-dual one in its lower bands and the progressive one near and above the barrier top.

In physical units $\lambda T_d$ is the amplitude of the timing modulation. For $T_d=10$~ps the thresholds of the four lower bands are 31, 45, 63 and 86~fs, of the order of the jitter considered in Sec.~\ref{sec:discussion}. Random jitter localizes every state at any amplitude, with $\gamma\propto w^2$ at weak disorder [Fig.~\ref{fig:scaling}(a)]. A quasiperiodic modulation instead leaves every state extended below its threshold; above it, in the lowest bands, it gives nearly the same $\gamma$ to every state of a band (80\% of the states within 5\% of one another), growing only logarithmically with $\lambda$. At $\kappa=1.087V_0$, where a random jitter of 100~fs half-width gives $\xiloc\approx28$ pulses, a quasiperiodic modulation of the same amplitude localizes no state of the band: none is localized up to $\lambda T_d\approx190$~fs, at least 40\% stay extended up to 0.5~ps, and all are localized only above 1~ps. Yazdani-Kachoei, Sacha, and Malomed found an Aubry--Andr\'e-like transition for a weak signal trapped by the cross-phase modulation of a quasiperiodic support wave, driven by the dispersion of the signal~\cite{yazdani2025}. In a soliton train the hopping is set by the band instead, and the depth of the timing modulation drives the transition, at a threshold that differs from band to band. Fibonacci trains of two spacings, whose transfer matrices obey the trace map of Kohmoto, Kadanoff, and Tang, which for a two-valued Fibonacci potential gives a Cantor spectrum of zero measure and critical states~\cite{kohmoto1983}, and quasiperiodic timing combined with random jitter are left for future work.

\section{Discussion}
\label{sec:discussion}

\subsection{Physical scales}

\begin{table}[t]
\caption{Conversion to physical units for an illustrative parameter set: a standard silica fiber with the pump at 1550~nm ($\beta_{2s}=-20$~ps$^2$/km, $\gamma_s=1.3$~W$^{-1}$km$^{-1}$), idealized so that the group-velocity-matched probe has $\beta_2=|\beta_{2s}|$ and $\gamma_c=\gamma_s$, which gives $C_x=2$ (Sec.~\ref{sec:smf} treats a real standard fiber, for which $C_x\approx5$); $^{a}$at $\kappa=1.087V_0$; $^{b}$for $T_R=3$~fs, $\alpha=0.2$~dB/km and energy spread $\pm1\%$ (Sec.~\ref{sec:pump}); $P_s=|\beta_{2s}|/(\gamma_s T_1^2)$.}
\label{tab:units}
\begin{ruledtabular}
\footnotesize
\begin{tabular}{lll}
Quantity & Normalized & Physical\\
\hline
Pulse spacing $T_d$ & 1 & 10 ps\\
Soliton width $T_1$ & $\tau_1=0.05$ & 0.5 ps\\
Length unit $T_d^2/\beta_2$ & $\xi=1$ & 5 km\\
Jitter half-width & $w=0.01$ & 100 fs (58 fs rms)\\
Probe detuning$^{a}$ & $\Omega=41.7$ & 0.66 THz\\
$\xiloc$ ($w=0.01$)$^{a}$ & 28 pulses & 280 ps\\
Bloch velocity$^{a}$ & 32 pulses per $\xi$ & 6.4 pulses/km\\
Pump peak power $P_s$ & -- & $\approx 60$ W\\
Raman jitter at 3~km$^{b}$ & -- & 0.85~ps rms\\
\end{tabular}
\end{ruledtabular}
\end{table}

Table~\ref{tab:units} converts the main quantities. The length unit, 5~km for $T_d=10$~ps, is the scale estimated in Ref.~\cite{agrawal2025}, which suggests wider pump solitons ($T_1=1$~ps, $\tau_1=0.1$) to limit higher-order nonlinear effects and a probe near 1145~nm; here we keep $\tau_1=0.05$, the duty cycle of the disordered grating of Ref.~\cite{zhang2024}. With $T_d=10$~ps, a jitter of 100~fs (half-width) gives $\xiloc\approx28$ pulses at $\kappa=1.087V_0$. The probe needs about 4~km of fiber to explore this length at its Bloch velocity. Over such lengths, however, the pump evolves (Sec.~\ref{sec:pump}): with 0.2~dB/km of loss and $T_R=3$~fs the probe keeps spreading beyond the localization length of the frozen grating. A larger, controlled jitter shortens both $\xiloc$ and the fiber needed: for $w=0.05$ (500~fs half-width), $\xiloc\approx6$ pulses would be explored within about 1~km of frozen grating. At $\kappa=1.087V_0$, an energy spread of $\pm1\%$ gives $\xiloc\approx4.7\times10^3$ pulses, far longer than the jitter-limited value. In practice, timing jitter therefore controls temporal localization. In a soliton fiber laser harmonically mode-locked to an acoustic resonance of a photonic crystal fiber, the 535-ps spacing between neighboring solitons fluctuates with a Gaussian distribution, measured over 230 pairs, whose full width at half maximum grows from 4.8 to 9.2~ps as the repetition rate is detuned from the resonance and the trapping of the solitons weakens~\cite{wang2025}, that is, by 1 to 2\% of the spacing, comparable to the jitter studied here. Jitter can also be added in a controlled way, for example by programmable delays, to scan $\xiloc$.

\begin{figure}[t]
\includegraphics[width=\columnwidth]{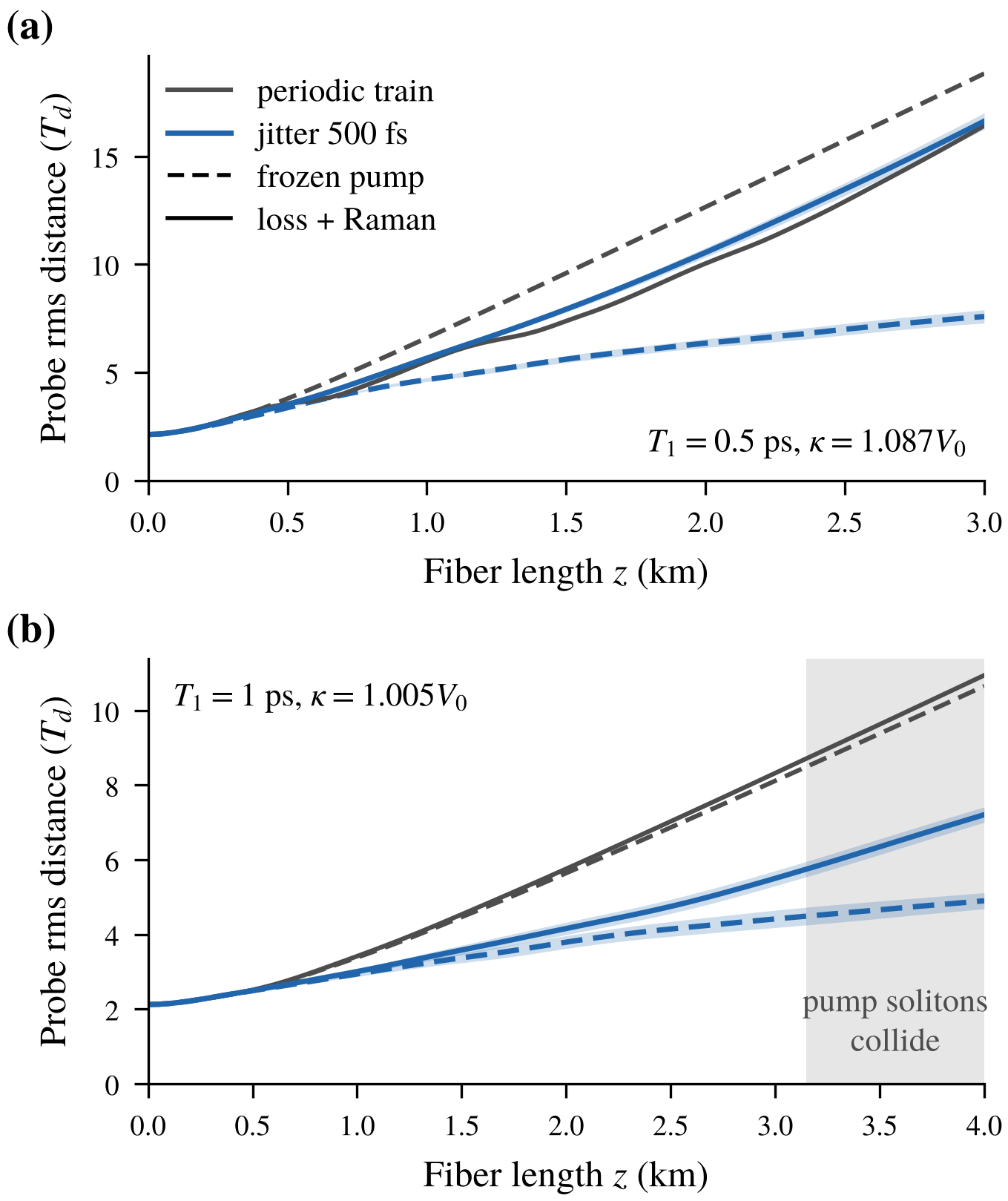}
\caption{Rms distance of the probe from its launch position, in the frame of the train, for a periodic train (gray) and for a train with a timing jitter of 500~fs half-width and an energy spread of $\pm1\%$ (blue; mean of eight realizations, band: standard error). Dashed: pump frozen at its launch shape. Solid: pump evolving with loss, third-order dispersion and Raman scattering, as in Sec.~\ref{sec:pump}. (a) Parameters of Table~\ref{tab:units}, $T_1=0.5$~ps and $\kappa=1.087V_0$. (b) $T_1=1$~ps ($\tau_1=0.1$, $P_s\approx15$~W) and $\kappa=1.005V_0$; in the shaded range neighboring solitons of the jittered train collide.}
\label{fig:design}
\end{figure}

Figure~\ref{fig:design} tests this proposal with the evolving pump of Sec.~\ref{sec:pump} and a jitter of 500~fs. The reference is the periodic train, in which the probe packet moves ballistically at its Bloch velocity, and the observable is the rms distance of the probe from its launch position in the frame of the train. For the parameters of Table~\ref{tab:units} [Fig.~\ref{fig:design}(a)] the frozen grating holds the probe at 0.71, 0.50 and 0.40 of the ballistic distance after 1, 2 and 3~km, but with the evolving pump the jittered and the periodic trains give the same distance within 7\%: the contrast is lost. Loss is not the cause, since with loss alone the ratio is 0.74, 0.60 and 0.55; nor is the Raman timing jitter, since an energy spread of $\pm0.1\%$ instead of $\pm1\%$ changes the result by less than its statistical error. The cause is the mean Raman delay of the train, 18~ps after 2~km, which accelerates the whole grating with respect to the probe: the walk-off, 17~ps/km at 2~km, shifts the probe detuning in the frame of the grating by 20\% and changes the propagation in the periodic train as much as in the disordered one. Because the Raman shift scales as $T_1^{-4}$, solitons of 1~ps avoid this [Fig.~\ref{fig:design}(b), with the probe at the center of the band between $0.93V_0$ and $1.08V_0$ of the grating with $\tau_1=0.1$]. The mean delay is then 1.2~ps after 2~km, the results with and without the Raman term differ by less than 4\%, and the probe in the jittered train stays at $0.88\pm0.02$, $0.72\pm0.03$ and $0.66\pm0.02$ of the distance reached in the periodic train after 1, 2 and 3~km (0.87, 0.67 and 0.54 for the frozen grating). The wider solitons attract each other more strongly, and in the jittered train neighboring solitons collide beyond about 3~km, which bounds the usable length. Pump solitons of 1~ps spaced by 10~ps, a controlled jitter of 500~fs and 2 to 3~km of fiber thus allow a single-pass observation of the localization, as a reduction of about 30\% of the probe displacement with respect to the periodic train.

Because each laser shot realizes a new disorder configuration, shot-to-shot statistics of the transmitted probe energy give access to the distribution of $\ln T$. In the frame of the pump $\kappa$ is conserved, so a probe launched ahead of the train at detuning $\Omega$ leaves it either at $\Omega$ (transmitted) or at the mirror frequency $-\Omega$ (reflected)~\cite{plansinis2015}, 1.3~THz away for the parameters of Table~\ref{tab:units}. A band-pass filter at the incident frequency followed by a photodiode thus records the transmitted energy of each shot, and a reference detector the incident energy. Each shot, however, measures $T$ averaged over the probe spectrum (Sec.~\ref{sec:experiment}). Averaging the transfer-matrix $T(\kappa)$ of 1024 trains of $N=70$ pulses ($w=0.01$, $\kappa=1.087V_0$, so that $N\approx2.5\,\xiloc$ and $\langle-\ln T\rangle=5.2$) over a Gaussian spectrum whose rms width is a tenth of the spacing of the transmission resonances, $\pi v_B/N$ with $v_B$ the Bloch velocity, changes $\langle\ln T\rangle$ and $\mathrm{var}(\ln T)$ by less than 4\%; a width of one spacing lowers them by 36\% and 76\%. The finer resolution needs a probe of 3.4~ns (full width at half maximum) and about 115~km of fiber for it to cross the train, and even a short probe needs 11~km; for $w=0.05$ and $N=16$ these lengths are 26 and 2.5~km. All exceed the one to two kilometers over which the grating stays frozen, so this test, unlike the single-pass observation of Fig.~\ref{fig:design}(b), needs a grating that stays frozen over much longer fibers. The measured statistics must also be compared with transfer-matrix ensembles of the same $N$ seen through the same probe spectrum: even for the exact $T$, $\mathrm{var}(\ln T)/\langle-\ln T\rangle$ is 1.56 at $N=70$, against the value 2 predicted for $N\gg\xiloc$. The relative standard error of this ratio is 8\% for 250 shots and 6\% for 500, the size of the ensembles of Fig.~\ref{fig:scaling}(c) (bootstrap over the 1024 trains). One shot in a hundred has $T<5\times10^{-6}$, so the detection must span more than five decades.

\subsection{A standard single-mode fiber}
\label{sec:smf}

\begin{figure}[t]
\includegraphics[width=\columnwidth]{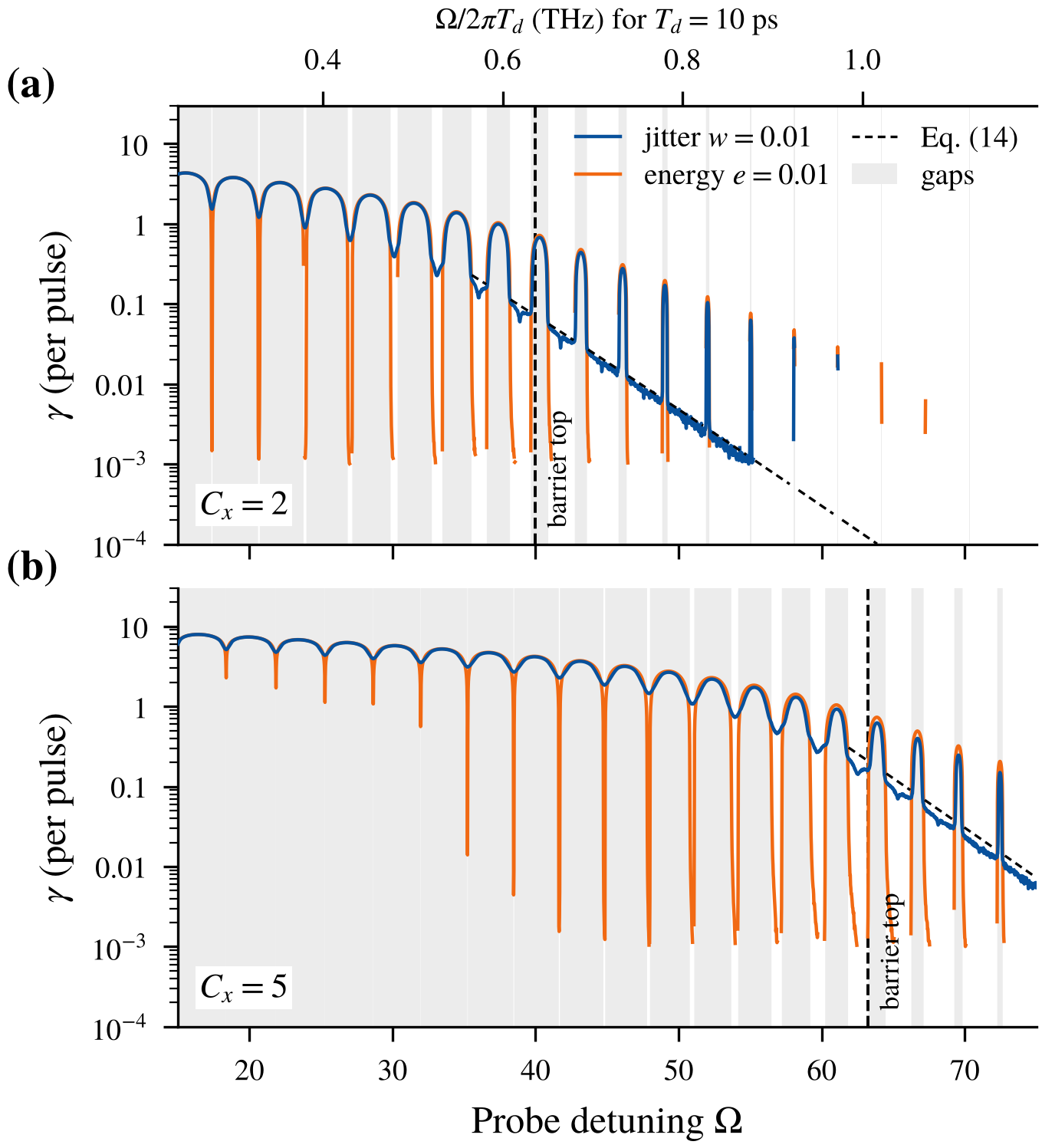}
\caption{Grating of Table~\ref{tab:units} [(a), $C_x=2$] and of a standard single-mode fiber [(b), $C_x=5$] with the noise of Table~\ref{tab:units}: Lyapunov exponent versus probe detuning $\Omega=(2\kappa)^{1/2}$ for timing jitter $w=0.01$ and energy noise $e=0.01$ (32 trains of 2000 pulses, drawn where $-\langle\ln T\rangle>4$, as in Fig.~\ref{fig:spectra}). Dashed: Eq.~\eqref{eq:gw}, where it gives $\xiloc\ge3$ pulses. Shaded: gaps of the periodic train. Top axis: detuning in THz for $T_d=10$~ps; $\tau_1=0.05$.}
\label{fig:cx}
\end{figure}

Table~\ref{tab:units} keeps the idealized $C_x=2$ of Ref.~\cite{zhang2024}, which assumes $\beta_2=|\beta_{2s}|$ and $\gamma_c=\gamma_s$. A step-index model of a standard single-mode fiber (Sec.~\ref{sec:checks}) shows how a real fiber departs from it. For a pump at 1550~nm it places the group-velocity-matched probe at 1093--1127~nm, close to the 1145~nm of Ref.~\cite{agrawal2025}, with $\beta_2=13$--15~ps$^2$/km against $|\beta_{2s}|=18$--21~ps$^2$/km, and the smaller mode area at the probe wavelength raises $\gamma_c$ to about $1.7\gamma_s$. Hence $C_x=4.7$--5.0, and the length unit $T_d^2/\beta_2$ is about 7~km. $C_x$ approaches 2 only as the pump approaches the zero-dispersion wavelength ($C_x=2.8$ for a pump at 1400~nm, with a length unit of 17~km). The fiber also guides a second mode at the probe wavelength, so the probe must be launched into the fundamental mode.

Figure~\ref{fig:cx} compares the two gratings for the noise of Table~\ref{tab:units}. With $C_x=5$ the barrier top moves from $\Omega=40$ to 63 (1.0~THz for $T_d=10$~ps), and below $\Omega\approx55$ the bands are so narrow that the 100-fs jitter confines the probe to one or two pulses; at $\Omega=41.7$, the detuning of the state of Ref.~\cite{zhang2024}, $\xiloc=0.4$ pulse. Near the barrier top the same jitter gives $\xiloc=5$--6 pulses in the last band below it and 10--13 pulses in the first band above it (at $q=\pi/3$ and $2\pi/3$), against 22--29 pulses in the band of Ref.~\cite{zhang2024} for $C_x=2$. With Bloch velocities of 35--49 pulses per unit $\xi$ and the 7-km length unit, the probe explores these lengths within 1--2~km of fiber, against about 4~km for $C_x=2$, which eases the race against the evolving pump of Sec.~\ref{sec:pump}. Energy noise of $\pm1\%$ still gives $\xiloc$ of several hundred to a few thousand pulses near the barrier top, so timing jitter remains the control parameter, and the picture of Sec.~\ref{sec:results} holds.

\subsection{Limitations and further physics}

The transfer-matrix results and the simulations of Secs.~\ref{sec:td} and \ref{sec:experiment} assume a grating frozen in the frame of the pump. Section~\ref{sec:pump} adds fiber loss, third-order dispersion, the Raman response and the interactions of the pump solitons. The frozen-grating results apply as long as the grating changes little while the probe explores its localization length. Over longer fibers, loss widens the solitons and the Raman shift converts energy noise into timing jitter that grows along the fiber (dynamic disorder), and both spread the probe. Yazdani-Kachoei \emph{et al.} describe the bright-soliton support of Ref.~\cite{zhang2024} as less stable than a quasiperiodic support wave in the normal-dispersion regime, where modulational instability is typically absent~\cite{yazdani2025}; Sec.~\ref{sec:pump} quantifies how the soliton support evolves over the fiber lengths needed here. Anderson localization requires a potential that is frozen along the propagation; in paraxial optics, disorder that evolves along the propagation direction restores transport and can even make it faster than ballistic~\cite{segev2013}. The model still neglects probe-induced XPM on the pump, which is negligible for a weak probe but not for the strong probes of Sec.~\ref{sec:kerr}, the noise and polarization dynamics of a real pump source, and the full Raman response, whose slowly varying form in Eq.~\eqref{eq:gnlse} holds for pulses longer than about 0.1~ps~\cite{agrawalNFO}.

The crossover from static to dynamic disorder follows from two lengths: the fiber length that the probe needs to explore its localization length, about $(\xiloc/v_B)\,T_d^2/\beta_2$ with $v_B$ the Bloch velocity in pulses per unit $\xi$, and the length over which the grating changes. For the parameters of Fig.~\ref{fig:pump} the first is about 4~km ($\xiloc\approx28$ and $v_B=31.8$ at $\kappa=1.087V_0$), whereas loss widens the solitons by 5\% per kilometer and the Raman shift lifts the timing disorder above its launch value within 1~km, so the probe sees dynamic disorder; a controlled jitter $w=0.05$ ($\xiloc=6.3$) shortens the first length to about 1~km, but the mean Raman delay of the train then masks the localization [Fig.~\ref{fig:design}(a)]. Distributed amplification that compensates the loss would remove the adiabatic widening but not the Raman shift, which alone still spreads the probe to $27.4\,T_d$ at 5~km (Sec.~\ref{sec:pump}). Wider solitons slow the shift as $T_1^{-4}$, and because the Raman delays grow roughly as the square of the distance [Fig.~\ref{fig:pump}(b)], the length over which they build up a given timing disorder grows as $T_1^2$, fourfold for $T_1=1$~ps, at the price of lower and wider barriers, a different band structure (Fig.~\ref{fig:bands}, $\tau_1=0.1$) and a stronger attraction between neighbors: at $T_d=10$~ps, two in-phase solitons with $T_1=1$~ps first collide after about 6~km (Sec.~\ref{sec:model}), against 220~km for $T_1=0.5$~ps. Figure~\ref{fig:design}(b) shows that this trade is favorable over 2 to 3~km.

A stronger probe also opens the nonlinear regime of the periodic grating. Near the upper edge of a band, where the curvature of the band is negative, the repulsive Kerr term of the probe is expected to balance dispersion and form gap solitons, as Bragg solitons do in fiber gratings, where they were predicted with spectra inside the photonic gap~\cite{christodoulides1989,aceves1989} and observed near its upper edge~\cite{eggleton1996}; Bragg-soliton compression and fission have since been measured on chip~\cite{sahin2019}, and Ref.~\cite{tan2023} reviews Bragg solitons in fibers and on chips. Gap solitons of the spatiotemporal grating, and the bistable switching and pulse reflection that one of us studied in nonlinear fiber Bragg gratings~\cite{morais2006,furtado2012}, are left for a separate study.

\section{Conclusions}
\label{sec:conclusions}

Noise of a pump soliton train turns the spatiotemporal Bragg grating of Ref.~\cite{zhang2024} into a one-dimensional disordered medium in which the probe undergoes Anderson localization in time. Our main findings are the following.
\begin{qlist}
\item \emph{Scaling and its origin.} At weak disorder the localization length scales as the inverse square of the noise amplitude, with band-dependent prefactors spanning orders of magnitude, which second-order perturbation theory reproduces in closed form: for jitter, $\gamma=2k^2\langle x_m^2\rangle R_b/T_b$ is set by the reflectance of a single soliton barrier. At strong jitter $\gamma$ saturates at the random-phase limit of a single barrier, the regime of the disorder used in Ref.~\cite{zhang2024}.
\item \emph{Timing jitter is the control parameter.} For equal relative amplitudes, jitter localizes the probe far more strongly than energy noise: at $\kappa=1.087V_0$, $w=0.01$ gives $\xiloc=28$ pulses and $e=0.01$ gives $4.7\times10^3$. We believe that timing jitter, rather than energy noise, is the relevant control parameter for experiments; in a real fiber the Raman shift even turns energy noise into timing jitter [finding (5)].
\item \emph{Statistics.} Transmission fluctuations obey single-parameter scaling in the bands once the localization length exceeds the crossover length of Deych \textit{et al.} about tenfold, but not in the gaps, where transmission is deterministic tunneling.
\item \emph{Time domain.} Split-step simulations recover the localization length from the eigenstate profiles of probe packets, within two standard errors (5 to 16\% with 24 realizations) in seven of eight cases and within 22\% at the strongest energy noise. A simulated transmission measurement recovers $T(\kappa)$ up to the resolution set by the propagation distance, which also narrows the measured distribution of $\ln T$. The probe's own Kerr effect changes the localized cloud by less than 2\% up to a peak power of 1.2~W.
\item \emph{Real fiber.} When the pump evolves along the fiber, loss widens the solitons and weakens their reflection, and the Raman self-frequency shift turns energy noise into a timing jitter that grows to picoseconds within a few kilometers; both spread the probe beyond the localization length of the frozen grating, which holds only over the first one or two kilometers. For 0.5-ps solitons, even a controlled jitter of 500~fs does not help: the mean Raman delay of the train, which accelerates the grating with respect to the probe, masks the localization. With 1-ps solitons it does not, and over 2 to 3~km the probe moves about 30\% less in the jittered train than in the periodic one. In a standard single-mode fiber, where $C_x\approx5$, the same jitter localizes the probe within 5 to 13 pulses near the barrier top, explored in 1 to 2~km of fiber.
\item \emph{Quasiperiodic timing.} An Aubry--Andr\'e modulation of the timing localizes the probe only above a threshold, 31 to 86~fs for a 10-ps spacing in the bands between 0.46 and $0.81V_0$, which a tight-binding mapping predicts and at which all the states of a band localize together; near and above the barrier top, localized and extended states coexist over a wide range of modulation depths.
\end{qlist}
For an experiment, these findings call for a localization length short enough to be explored before the pump changes, which favors a controlled jitter of several hundred femtoseconds, and for a pump that evolves slowly, through loss compensation or wider solitons: 1-ps solitons spaced by 10~ps with a jitter of 500~fs allow a single-pass observation over 2 to 3~km (Fig.~\ref{fig:design}). A shot-to-shot test of single-parameter scaling asks for more: a probe spectrum about ten times narrower than the spacing of the transmission resonances, which takes tens of kilometers of frozen grating. More generally, these results set the timing and energy stability that a pump source needs in order to observe, or to avoid, temporal Anderson localization in fibers.

\begin{acknowledgments}
We acknowledge financial support from the Brazilian agencies FUNCAP (Funda\c{c}\~ao Cearense de Apoio ao Desenvolvimento Cient\'{\i}fico e Tecnol\'ogico) and CNPq (Conselho Nacional de Desenvolvimento Cient\'{\i}fico e Tecnol\'ogico).
\end{acknowledgments}

\section*{Data availability}
The code that produces all results and figures of this article, and the data behind the figures, are openly available at Zenodo~\cite{morais2026zenodo}.

\section*{Use of artificial intelligence}
The authors used Claude (Anthropic; models Claude Opus 5.5 and Claude Fable 5.2) throughout this work. Under the authors' direction it wrote and ran the simulation code, produced the figures, drafted the manuscript, and assisted with the literature search. The authors set the goals of the work, chose among the analyses it proposed, ran the simulations on their own computers, thoroughly checked the code, and reviewed and approved the results and the final text, for which they take full responsibility.

\section*{Competing interests}
The authors declare no competing interests.

\bibliography{references}

\end{document}


\title{Supplemental Material for ``Localization of probe pulses in spatiotemporal Bragg gratings induced by noisy soliton trains in optical fibers: Theory and simulations''}

\author{A. F. Morais}
\affiliation{Laborat\'orio de F\'isica Computacional Aplicada, Universidade Regional do Cariri, 63041-235, Juazeiro do Norte, Cear\'{a}, Brazil}

\author{C. E. S. Nogueira}
\affiliation{Laborat\'orio de F\'isica Computacional Aplicada, Universidade Regional do Cariri, 63041-235, Juazeiro do Norte, Cear\'{a}, Brazil}

\date{\today}

\maketitle

Equations, tables and sections of this Supplemental Material carry the prefix S. Numbers without a prefix refer to the main text.

\section{Wave equation, single barrier and unit cell}
\label{sec:setup}

Stationary states of the probe obey Eq.~(5) of the main text,
\begin{equation}
-\frac12 a''+V(\tau)\,a=\kappa\,a ,
\label{eq:schr}
\end{equation}
with $\tau$ in units of the pulse spacing. Pulse $m$ creates the barrier $(C_x/\tau_1^2)\sech^2[(\tau-\tau_m)/\tau_1]$, a P\"oschl--Teller barrier of dimensionless strength $U=2C_x$ ($U=4$ for $C_x=2$). We write $k=\sqrt{2\kappa}$ (the normalized detuning $\Omega$ of the main text), $y\equiv k\tau_1$ and $p\equiv\sqrt{U-1/4}$ ($p=1.936$ for $U=4$). The barriers do not overlap: at a distance $0.4$ from a pulse center, $V<10^{-5}V_0$ (Sec.~III~A of the main text). Between barriers $m-1$ and $m$ the solution is
\begin{equation}
a(\tau)=A_m\,e^{ik(\tau-m)}+B_m\,e^{-ik(\tau-m)} ,
\label{eq:pw}
\end{equation}
with phases referred to the nominal position $m$ of pulse $m$.

\subsection{Single barrier}

Let $\sigma=\tau-m$, with the barrier centered at $\sigma=0$. The scattering solution is $e^{ik\sigma}+r_b\,e^{-ik\sigma}$ on the left and $t_b\,e^{ik\sigma}$ on the right, with $T_b=|t_b|^2$ and $R_b=|r_b|^2$. The matrix $\Mb$ takes the amplitudes $(A,B)$ on the left of the barrier to those on the right, both referred to $\sigma=0$. The scattering solution gives $\Mb\,(1,r_b)^{T}=(t_b,0)^{T}$, and its mirror image ($\sigma\to-\sigma$; the barrier is symmetric) gives $\Mb\,(0,t_b)^{T}=(r_b,1)^{T}$. Hence
\begin{equation}
\Mb=\begin{pmatrix}(t_b^2-r_b^2)/t_b & r_b/t_b\\[2pt] -r_b/t_b & 1/t_b\end{pmatrix}.
\label{eq:Mb_general}
\end{equation}
For a real and symmetric potential the scattering matrix is unitary, $|t_b|^2+|r_b|^2=1$ and $t_b r_b^*+r_b t_b^*=0$. Thus $r_b/t_b$ is purely imaginary and $(t_b^2-r_b^2)/t_b=1/t_b^*$. We define
\begin{equation}
\cosh\eta=\frac{1}{|t_b|},\qquad \sinh\eta=\left|\frac{r_b}{t_b}\right|,\qquad \varphi_b=\arg t_b ,
\label{eq:eta_def}
\end{equation}
so that $\sinh^2\eta=R_b/T_b$. For the P\"oschl--Teller barrier $r_b/t_b=-i\sinh\eta$ (checked in Sec.~\ref{sec:numerics}), and
\begin{equation}
\Mb=\begin{pmatrix}e^{i\varphi_b}\cosh\eta & -i\sinh\eta\\[2pt] i\sinh\eta & e^{-i\varphi_b}\cosh\eta\end{pmatrix},\qquad \det\Mb=1 .
\label{eq:Mb}
\end{equation}
The opposite sign of $r_b/t_b$ amounts to $\eta\to-\eta$, which changes none of the results below.

\subsection{Free propagation and unit cell}

Moving the phase reference from $m$ to $m+d$ multiplies $A$ by $e^{ikd}$ and $B$ by $e^{-ikd}$,
\begin{equation}
\Pm(d)=\begin{pmatrix}e^{ikd}&0\\0&e^{-ikd}\end{pmatrix},
\label{eq:P}
\end{equation}
which is the matrix $\mathsf F(d)$ of the main text in the plane-wave basis. From the center of pulse $m$ to the center of pulse $m+1$ the transfer matrix is $\mathsf C_m=\Pm(1)\,\Mb^{(m)}$, where $\Mb^{(m)}$ is the matrix of barrier $m$ referred to $m$. In the periodic train all cells are equal to
\begin{equation}
\Mcell=\Pm(1)\,\Mb,\qquad \tfrac12\Tr\Mcell=\cosh\eta\,\cos\psi\equiv\cos q,\qquad \psi=k+\varphi_b ,
\label{eq:dispersion}
\end{equation}
the dispersion relation quoted in Sec.~IV~C of the main text. In the bands $|\cos q|<1$ and $\Mcell$ has eigenvalues $e^{\pm iq}$, with $0<q<\pi$. The trace does not depend on the basis: $\cos q$ is the half-trace $D(\kappa)$ of the main text, up to the neglected tails of the barriers.

\section{Lyapunov exponent to second order}
\label{sec:general}

With disorder we write $\mathsf C_m=\Mcell(\Id+\Dm_m)$. In the two disorder models of the main text (Sec.~II~C), $\Dm_m$ depends only on $x_m$ or only on $\varepsilon_m$, so that the $\Dm_m$ of different cells are independent, and $\det\mathsf C_m=1$.

\subsection{Bloch basis}

Let $\bm e_+$ be the eigenvector of $\Mcell$ with eigenvalue $e^{iq}$, normalized to unit flux, $|\bm e_+^\dagger\sigma_z\bm e_+|=1$, and $\bm e_-=\sigma_x\bm e_+^*$ its time-reversed partner, with eigenvalue $e^{-iq}$ ($\sigma_x$ and $\sigma_z$ are Pauli matrices). In the basis $\mathsf S=(\bm e_+,\bm e_-)$, $\mathsf S^{-1}\Mcell\mathsf S={\rm diag}(e^{iq},e^{-iq})$, and every cell matrix keeps the form $\begin{pmatrix}\alpha&\beta\\ \beta^*&\alpha^*\end{pmatrix}$ with $|\alpha|^2-|\beta|^2=1$, imposed by flux conservation and time-reversal invariance. Since ${\rm diag}(e^{-iq},e^{iq})$ also has this form, $\Id+\Dm_m^{B}$, with $\Dm_m^{B}\equiv\mathsf S^{-1}\Dm_m\mathsf S$, has it exactly. To first order in the disorder,
\begin{equation}
\Dm_m^{B}=\begin{pmatrix} i\alpha_m & b_m\\ b_m^* & -i\alpha_m\end{pmatrix},\qquad \alpha_m\ \text{real}.
\label{eq:DeltaB}
\end{equation}
The number $\alpha_m$ shifts the phase of the Bloch waves, and $b_m$ is the amplitude with which the perturbation of barrier $m$ scatters one Bloch wave into the other.

\subsection{Growth of a real solution}

A real solution $a(\tau)$ has amplitudes $(u_m,u_m^*)$ in the Bloch basis, and cell $m$ gives
\begin{equation}
u_{m+1}=e^{iq}\left[\left(1+\Delta^{B}_{m,11}\right)u_m+\Delta^{B}_{m,12}\,u_m^*\right].
\label{eq:recursion}
\end{equation}
With $u_m=|u_m|e^{i\chi_m}$,
\begin{equation}
\ln\left|\frac{u_{m+1}}{u_m}\right|=\ln|1+z_m|,\qquad z_m=\Delta^{B}_{m,11}+\Delta^{B}_{m,12}\,e^{-2i\chi_m},
\label{eq:lnz}
\end{equation}
and $\ln|1+z|=\operatorname{Re}z-\tfrac12\operatorname{Re}z^2+O(z^3)$. The phase $\chi_m$ depends only on the previous cells and is therefore independent of $\Dm_m$. We assume that $\chi_m$ is uniformly distributed in $[0,2\pi)$. The terms in $e^{-2i\chi_m}$ and $e^{-4i\chi_m}$ then average to zero, and
\begin{equation}
\left\langle\ln|1+z_m|\right\rangle=\left\langle\operatorname{Re}\Delta^{B}_{m,11}\right\rangle+\tfrac12\langle\alpha_m^2\rangle+O(\delta^3),
\label{eq:avg}
\end{equation}
where $\delta$ measures the disorder. The real part of $\Delta^{B}_{m,11}$ is of second order: $|1+\Delta^{B}_{m,11}|^2-|\Delta^{B}_{m,12}|^2=1$ gives $\operatorname{Re}\Delta^{B}_{m,11}=(|b_m|^2-\alpha_m^2)/2+O(\delta^3)$. Hence
\begin{equation}
\gamma=\lim_{N\to\infty}\frac1N\ln|u_N|=\frac12\left\langle|b_m|^2\right\rangle ,
\label{eq:gamma_b}
\end{equation}
the result used in Sec.~IV~C of the main text. The growth rate of $|u_N|$ is that of the product $\mathsf M_N$, that is, the $\gamma$ of Eq.~(10) of the main text.

\subsection{Validity of the uniform-phase assumption}

The average over $\chi_m$ requires that the deterministic rotation $\chi\to\chi+q$ per cell spreads the phase faster than the disorder perturbs it. This fails near the band edges, where $2q\to0$ or $2\pi$ and the terms in $e^{-2i\chi_m}$ no longer average to zero, and at the band center, $q=\pi/2$, where $4q=2\pi$ and the same happens to the terms in $e^{-4i\chi_m}$. The latter is the band-center anomaly of Kappus and Wegner \cite{kappus1981}, discussed in Sec.~IV~C of the main text, which also gives the range of $q$ over which Eqs.~(14) and (15) agree with the transfer-matrix results.

\subsection{Basis-independent form}

Let $\Jm=(\Mcell-\cos q)/\sin q$. By the Cayley--Hamilton theorem, $\Jm^2=-\Id$ and $\Mcell=\cos q+\Jm\sin q$; in the Bloch basis $\Jm={\rm diag}(i,-i)$. With Eq.~\eqref{eq:DeltaB}, to first order, $\Tr\Dm_m^2=2|b_m|^2-2\alpha_m^2$ and $\Tr(\Dm_m\Jm)=-2\alpha_m$. Hence
\begin{equation}
|b_m|^2=\frac12\Tr\Dm_m^2+\frac14\left[\Tr(\Dm_m\Jm)\right]^2 .
\label{eq:b_invariant}
\end{equation}
The traces do not depend on the basis, so Eq.~\eqref{eq:b_invariant} can be evaluated in the plane-wave basis, without constructing $\bm e_\pm$.

\section{One cell of the train}
\label{sec:cell}

In cell $m$ only the barrier changes, $\Mb^{(m)}=\Mb+\delta\Mb^{(m)}$, and
\begin{equation}
\Dm_m=\Mcell^{-1}\,\Pm(1)\,\delta\Mb^{(m)}=\Mb^{-1}\,\delta\Mb^{(m)}\equiv\Gm_m .
\label{eq:G}
\end{equation}
Since $\det\Mb^{(m)}=1$ for any parameters, $\Tr\Gm_m=0$ to first order, and $\Tr(\Gm_m\Jm)=\Tr(\Gm_m\Pm\Mb)/\sin q$, with $\Pm\equiv\Pm(1)$. Equation~\eqref{eq:b_invariant} becomes
\begin{equation}
|b_m|^2=\frac12\Tr\Gm_m^2+\frac{\left[\Tr(\Gm_m\Pm\Mb)\right]^2}{4\sin^2q} .
\label{eq:b_cell}
\end{equation}

\section{Timing jitter: Eq.~(14)}
\label{sec:jitter}

Barrier $m$ is centered at $m+x_m$. Referred to $m$, its matrix is, exactly,
\begin{equation}
\Mb^{(m)}=\Pm(-x_m)\,\Mb\,\Pm(x_m)=\begin{pmatrix}e^{i\varphi_b}\cosh\eta & -i\sinh\eta\,e^{-2ikx_m}\\[2pt] i\sinh\eta\,e^{2ikx_m} & e^{-i\varphi_b}\cosh\eta\end{pmatrix}:
\label{eq:Mb_jitter}
\end{equation}
$t_b$ does not change, and $r_b/t_b$ acquires the factor $e^{-2ikx_m}$. To first order in $x_m$,
\begin{equation}
\delta\Mb^{(m)}=ikx_m\,[\Mb,\sigma_z]=-2kx_m\sinh\eta\;\sigma_x ,
\label{eq:dMb_jitter}
\end{equation}
and
\begin{equation}
\Gm_m=-2kx_m\sinh\eta\;\Mb^{-1}\sigma_x=-2kx_m\sinh\eta\begin{pmatrix}i\sinh\eta & e^{-i\varphi_b}\cosh\eta\\[2pt] e^{i\varphi_b}\cosh\eta & -i\sinh\eta\end{pmatrix}.
\label{eq:G_jitter}
\end{equation}
Then
\begin{align}
\Tr\Gm_m^2&=8k^2x_m^2\sinh^2\eta\left(\cosh^2\eta-\sinh^2\eta\right)=8k^2x_m^2\sinh^2\eta ,\label{eq:trG2_jitter}\\
\Tr(\Gm_m\Pm\Mb)&=-2kx_m\sinh\eta\,\Tr\!\left(\Mb^{-1}\sigma_x\Pm\Mb\right)=-2kx_m\sinh\eta\,\Tr(\sigma_x\Pm)=0 .\label{eq:trGPM_jitter}
\end{align}
The second trace vanishes because $\sigma_x\Pm$ has no diagonal elements: the displacement only rotates the phase of $r_b$, and no factor of the Bloch phase survives. With Eqs.~\eqref{eq:b_cell} and \eqref{eq:gamma_b},
\begin{equation}
|b_m|^2=4k^2x_m^2\sinh^2\eta,\qquad \gamma=2k^2\langle x_m^2\rangle\sinh^2\eta=2k^2\langle x_m^2\rangle\frac{R_b}{T_b} .
\label{eq:gamma_jitter}
\end{equation}
By Eq.~(6) of the main text [Eq.~\eqref{eq:Tb} below], $R_b/T_b=(1-T_b)/T_b=\cosh^2(\pi p)/\sinh^2(\pi k\tau_1)$. For $x_m$ uniform in $[-w,w]$, $\langle x_m^2\rangle=w^2/3$, and
\begin{equation}
\gamma=\frac{2k^2w^2}{3}\,\frac{\cosh^2\!\left(\pi\sqrt{U-1/4}\right)}{\sinh^2(\pi k\tau_1)} ,
\label{eq:eq14}
\end{equation}
which is Eq.~(14) of the main text.

\emph{Delta barriers.} For $V=\alpha\sum_m\delta(\tau-m-x_m)$, $r_b/t_b=-i\alpha/k$, and Eq.~\eqref{eq:gamma_jitter} gives $\gamma=2\alpha^2\langle x_m^2\rangle$, independent of $\kappa$. Section~IV~C of the main text compares this limit with Eq.~(8.39) of Ref.~\cite{izrailev2012}.

\section{Energy noise: Eq.~(15)}
\label{sec:energy}

By Eq.~(7) of the main text, barrier $m$ is $(C_x/\tau_1^2)(1+\varepsilon_m)^2\sech^2[(1+\varepsilon_m)(\tau-m)/\tau_1]$: a P\"oschl--Teller barrier with the same $U$, width $\tau_1/(1+\varepsilon_m)$, centered at $m$. At fixed $U$, $\Mb$ depends on $k$ and $\tau_1$ only through $y=k\tau_1$, and the noise replaces $y$ by $y/(1+\varepsilon_m)$. To first order $\delta y=-\varepsilon_m y$ and
\begin{equation}
\delta\eta=-\varepsilon_m\,y\,\eta',\qquad \delta\varphi_b=-\varepsilon_m\,y\,\varphi_b' ,
\label{eq:deta}
\end{equation}
with primes for derivatives with respect to $y=k\tau_1$, as in the main text. Then $\Gm_m=\delta\eta\,\Gm_\eta+\delta\varphi_b\,\Gm_\varphi$, with the generators
\begin{align}
\Gm_\eta&\equiv\Mb^{-1}\partial_\eta\Mb=\begin{pmatrix}0&-ie^{-i\varphi_b}\\ ie^{i\varphi_b}&0\end{pmatrix},\label{eq:Geta}\\
\Gm_\varphi&\equiv\Mb^{-1}\partial_{\varphi_b}\Mb=\begin{pmatrix}i\cosh^2\eta&\sinh\eta\cosh\eta\,e^{-i\varphi_b}\\ \sinh\eta\cosh\eta\,e^{i\varphi_b}&-i\cosh^2\eta\end{pmatrix}.\label{eq:Gphi}
\end{align}
The traces needed are
\begin{align}
&\Tr\Gm_\eta^2=2,\qquad \Tr\Gm_\varphi^2=-2\cosh^2\eta,\qquad \Tr(\Gm_\eta\Gm_\varphi)=0,\label{eq:traces1}\\
&\Tr(\Gm_\eta\Pm\Mb)=2\sinh\eta\cos\psi,\qquad \Tr(\Gm_\varphi\Pm\Mb)=-2\cosh\eta\sin\psi ,\label{eq:traces2}
\end{align}
and Eq.~\eqref{eq:b_cell} gives
\begin{equation}
|b_m|^2=\delta\eta^2-\cosh^2\eta\;\delta\varphi_b^2+\frac{\left(\sinh\eta\cos\psi\;\delta\eta-\cosh\eta\sin\psi\;\delta\varphi_b\right)^2}{\sin^2q} .
\label{eq:b_energy_raw}
\end{equation}
To factor this expression we multiply it by $\sin^2q$ and use $\cos q=\cosh\eta\cos\psi$, that is, $\sin^2q=1-\cosh^2\eta\cos^2\psi$. The coefficients become
\begin{align*}
\delta\eta^2:&\quad \sin^2q+\sinh^2\eta\cos^2\psi=1-\cos^2\psi=\sin^2\psi ,\\
\delta\varphi_b^2:&\quad \cosh^2\eta\left(\sin^2\psi-\sin^2q\right)=\cosh^2\eta\cos^2\psi\left(\cosh^2\eta-1\right)=\sinh^2\eta\cos^2q ,\\
\delta\eta\,\delta\varphi_b:&\quad -2\sinh\eta\cosh\eta\cos\psi\sin\psi=-2\sinh\eta\sin\psi\cos q ,
\end{align*}
so that
\begin{equation}
|b_m|^2=\frac{\left(\sin\psi\;\delta\eta-\sinh\eta\cos q\;\delta\varphi_b\right)^2}{\sin^2q} .
\label{eq:b_energy}
\end{equation}
With Eqs.~\eqref{eq:deta} and \eqref{eq:gamma_b},
\begin{equation}
\gamma=\frac{\langle\varepsilon_m^2\rangle(k\tau_1)^2}{2\sin^2q}\left(\eta'\sin\psi-\varphi_b'\sinh\eta\cos q\right)^2 ,
\label{eq:eq15}
\end{equation}
which is Eq.~(15) of the main text. For $\varepsilon_m$ uniform in $[-e,e]$, $\langle\varepsilon_m^2\rangle=e^2/3$. With the 81 equally spaced values used in the main text, $\langle\varepsilon_m^2\rangle=41e^2/120$, which is 2.5\% larger; this is the value used in the comparisons.

Unlike in Eq.~\eqref{eq:eq14}, the factor $1/\sin^2q$ does not cancel here, and Eq.~\eqref{eq:eq15} grows toward the band edges. It vanishes where $\eta'\sin\psi=\varphi_b'\sinh\eta\cos q$.

\section{The P\"oschl--Teller barrier}
\label{sec:PT}

For $U>1/4$, with phases referred to the center of the barrier,
\begin{equation}
t_b=\frac{\Gamma\!\left(\tfrac12-iy-ip\right)\Gamma\!\left(\tfrac12-iy+ip\right)}{\Gamma(-iy)\,\Gamma(1-iy)} ,
\label{eq:tb}
\end{equation}
a formula that Sec.~\ref{sec:numerics} checks against the direct integration of Eq.~\eqref{eq:schr}. From $|\Gamma(\tfrac12+iz)|^2=\pi/\cosh\pi z$, $|\Gamma(iz)|^2=\pi/(z\sinh\pi z)$ and $|\Gamma(1+iz)|^2=\pi z/\sinh\pi z$ follows Eq.~(6) of the main text,
\begin{equation}
T_b=\frac{\sinh^2(\pi y)}{\cosh\pi(y+p)\,\cosh\pi(y-p)}=\frac{\sinh^2(\pi y)}{\sinh^2(\pi y)+\cosh^2(\pi p)},\qquad \sinh\eta=\frac{\cosh(\pi p)}{\sinh(\pi y)} .
\label{eq:Tb}
\end{equation}
Differentiating,
\begin{equation}
\eta'=-\frac{\pi\cosh(\pi p)\cosh(\pi y)}{\sinh(\pi y)\sqrt{\sinh^2(\pi y)+\cosh^2(\pi p)}} .
\label{eq:etap}
\end{equation}
The phase is $\varphi_b=\operatorname{Im}\ln t_b$. With $d\ln\Gamma(c-iy)/dy=-i\Psi(c-iy)$, where $\Psi=\Gamma'/\Gamma$ is the digamma function, $\Psi(z^*)=\Psi(z)^*$ and $\Psi(-iy)=\Psi(1-iy)-i/y$,
\begin{equation}
\varphi_b'=2\operatorname{Re}\Psi(1+iy)-\operatorname{Re}\Psi\!\left[\tfrac12+i(y+p)\right]-\operatorname{Re}\Psi\!\left[\tfrac12+i(y-p)\right].
\label{eq:phip}
\end{equation}
Table~\ref{tab:barrier} lists these quantities at the three values of $\kappa$ of Fig.~3 of the main text.

\begin{table}[b]
\caption{Barrier quantities and second-order coefficients, $\gamma/\langle x_m^2\rangle$ from Eq.~\eqref{eq:gamma_jitter} and $\gamma/\langle\varepsilon_m^2\rangle$ from Eq.~\eqref{eq:eq15}, for $C_x=2$ and $\tau_1=0.05$. At $\kappa/V_0=0.459$, $q/\pi=0.357$; the value $\cos q=0.5$ lies at $\kappa/V_0=0.45936$, because the band is narrow and the rounding of $\kappa$ changes $q$.}
\label{tab:barrier}
\begin{ruledtabular}
\begin{tabular}{ccccccccccc}
$\kappa/V_0$ & $k$ & $k\tau_1$ & $|t_b|$ & $\varphi_b$ & $\sinh\eta$ & $q/\pi$ & $\eta'$ & $\varphi_b'$ & $\gamma/\langle x_m^2\rangle$ & $\gamma/\langle\varepsilon_m^2\rangle$\\
\hline
0.459 & 27.100 & 1.3550 & 0.15885 & $2.8142$ & 6.2155 & 0.3573 & $-3.1030$ & 0.2058 & $5.674\times10^{4}$ & 7.299\\
0.800 & 35.777 & 1.7889 & 0.53235 & $-3.0579$ & 1.5902 & 0.3346 & $-2.6595$ & 1.6993 & $6.473\times10^{3}$ & 32.41\\
1.087 & 41.704 & 2.0852 & 0.84731 & $-2.4888$ & 0.6268 & 0.4793 & $-1.6685$ & 1.9119 & $1.367\times10^{3}$ & 6.638\\
\end{tabular}
\end{ruledtabular}
\end{table}

\section{Numerical verification}
\label{sec:numerics}

The tests use $C_x=2$ ($U=4$) and $\tau_1=0.05$, as in Fig.~3 of the main text, and a short script written for this Supplemental Material (\texttt{sm\_weak\_disorder\_check.py}; NumPy and SciPy only), which shares no code with the programs used for the main text.

\emph{(i) Single barrier.} The direct integration of Eq.~\eqref{eq:schr} across one barrier (explicit Runge--Kutta method of order 8, relative tolerance $10^{-12}$, $|\tau|\le1.2$) gives $t_b$ and $r_b$ at $\kappa/V_0=0.30$, 0.459, 0.800, 1.087 and 1.30. Equation~\eqref{eq:tb} reproduces $t_b$, in modulus and phase, with a maximum relative deviation of $7\times10^{-12}$, and Eq.~\eqref{eq:Tb} reproduces $|r_b/t_b|$ within $1\times10^{-12}$. In all cases $r_b/t_b$ is purely imaginary, $|\operatorname{Re}(r_b/t_b)|\le3\times10^{-13}\,|r_b/t_b|$, with negative imaginary part: $r_b/t_b=-i\sinh\eta$.

\emph{(ii) Derivatives.} Equations~\eqref{eq:etap} and \eqref{eq:phip} agree with centered differences of Eqs.~\eqref{eq:Tb} and \eqref{eq:tb} (step $10^{-5}$ in $y$) within $2\times10^{-10}$ at the three values of $\kappa$ of Table~\ref{tab:barrier}.

\emph{(iii) Lyapunov exponent.} We propagate real solutions with products of exact cell matrices, with no expansion in the disorder: Eq.~\eqref{eq:Mb_jitter} with $x_m$ uniform in $[-w,w]$ for the jitter, and the matrix \eqref{eq:Mb} of the barrier of width $\tau_1/(1+\varepsilon_m)$, with $\eta$ and $\varphi_b$ from Eqs.~\eqref{eq:Tb} and \eqref{eq:tb} and the 81 equally spaced values of $\varepsilon_m$ of the main text, for the energy noise. Each estimate uses 128 trains of $1.2\times10^5$ cells, of which the first $2\times10^4$ are discarded; $\gamma$ is the mean growth rate of $|A_m|$ per cell, and the quoted uncertainty is the standard error over the 128 trains. Table~\ref{tab:lyap} compares the result with Eqs.~\eqref{eq:eq14} and \eqref{eq:eq15}.

\begin{table}[t]
\caption{Lyapunov exponent from products of exact transfer matrices ($\gamma_{\rm num}$, mean of 128 trains with its standard error) and from Eqs.~(14) and (15) of the main text, in units of $10^{-3}$, and their ratio.}
\label{tab:lyap}
\begin{ruledtabular}
\begin{tabular}{ccccccc}
 & \multicolumn{3}{c}{Timing jitter, $w=10^{-3}$} & \multicolumn{3}{c}{Energy noise, $e=0.02$}\\
$\kappa/V_0$ & $\gamma_{\rm num}$ & Eq.~(14) & ratio & $\gamma_{\rm num}$ & Eq.~(15) & ratio\\
\hline
0.459 & $18.73\pm0.04$ & 18.91 & $0.990\pm0.002$ & $0.999\pm0.009$ & 0.998 & $1.001\pm0.009$\\
0.800 & $2.133\pm0.014$ & 2.158 & $0.989\pm0.006$ & $4.488\pm0.019$ & 4.429 & $1.013\pm0.004$\\
1.087 & $0.449\pm0.006$ & 0.456 & $0.987\pm0.013$ & $0.916\pm0.009$ & 0.907 & $1.010\pm0.010$\\
\end{tabular}
\end{ruledtabular}
\end{table}

\begin{table}[t]
\caption{Ratio $\gamma_{\rm num}/\gamma$ of the exact-product result to Eq.~(14) or (15) as the disorder amplitude changes, for the two cases of Table~\ref{tab:lyap} that deviate most from one. The deviation grows with the amplitude.}
\label{tab:orders}
\begin{ruledtabular}
\begin{tabular}{cccc}
\multicolumn{2}{c}{Timing jitter, $\kappa/V_0=0.459$} & \multicolumn{2}{c}{Energy noise, $\kappa/V_0=0.800$}\\
$w$ & ratio & $e$ & ratio\\
\hline
$5\times10^{-4}$ & $1.001\pm0.004$ & 0.01 & $1.014\pm0.009$\\
$1\times10^{-3}$ & $0.990\pm0.002$ & 0.02 & $1.013\pm0.004$\\
$2\times10^{-3}$ & $0.944\pm0.001$ & 0.04 & $1.039\pm0.002$\\
\end{tabular}
\end{ruledtabular}
\end{table}

The six ratios of Table~\ref{tab:lyap} lie within 1.4\% of one. Two of them differ from one by three or more standard errors: $-1.0\%$ for jitter at $\kappa/V_0=0.459$ and $+1.3\%$ for energy noise at $\kappa/V_0=0.800$. Table~\ref{tab:orders} shows that these deviations grow with the disorder amplitude, as expected from the terms beyond second order: for jitter at $\kappa/V_0=0.459$, where $\sinh\eta=6.2$, the scattering amplitude $|b_m|=2k|x_m|\sinh\eta$ reaches 0.34 at $|x_m|=w=10^{-3}$; the ratio is $1.001\pm0.004$ at $w=5\times10^{-4}$ and falls to 0.944 at $w=2\times10^{-3}$. For $w=10^{-3}$, Eq.~\eqref{eq:eq14} gives $\xi_{\rm loc}=1/\gamma=53$, 463 and 2195 pulses at the three values of $\kappa$, the exact products give $53.4\pm0.1$, $469\pm3$ and $2225\pm29$, and the transfer matrices of the main text, which integrate each barrier over a finite window, give 54, 461 and 2235.

\section{Range of validity}
\label{sec:validity}

Equations~(14) and (15) require the following.

\emph{Weak disorder}, $|b_m|\ll1$: for jitter, $2kw\sinh\eta\ll1$; for energy noise, $e\,k\tau_1\,|\eta'\sin\psi-\varphi_b'\sinh\eta\cos q|\ll\sin q$.

\emph{Uniform phase} (Sec.~\ref{sec:general}): away from the band edges and from the band center, $q=\pi/2$. Section~IV~C of the main text quantifies the agreement with the transfer-matrix results across the bands and the size of the band-center anomaly.

\emph{Strong jitter.} When $kw$ is of order one, the phases between neighboring barriers become random and $\gamma$ tends to the random-phase limit, $\gamma_{\rm rp}=-\tfrac12\ln T_b$ [Eq.~(11) of the main text], as shown in Sec.~IV~B of the main text.

\bibliography{references}